\documentclass[10pt, a4paper]{article}
\usepackage[T1]{fontenc}
\usepackage[utf8]{inputenc}
\usepackage{lmodern}
\usepackage{geometry}
\usepackage{amsmath, amssymb, mathtools}
\usepackage{bm}
\usepackage{graphicx}
\usepackage{booktabs, longtable, multirow, array}
\usepackage{caption}
\usepackage{xcolor}
\usepackage{enumitem}
\usepackage{algorithm}
\usepackage{algorithmic}
\usepackage{siunitx}[=v2]
\usepackage[protrusion=false]{microtype}
\usepackage[affil-it]{authblk}
\usepackage[numbers]{natbib}
\usepackage{hyperref}
\hypersetup{colorlinks=true, linkcolor=blue, citecolor=blue, urlcolor=blue}
\usepackage{doi}
\usepackage{cleveref}
\newcommand{\pd}[2]{\frac{\partial #1}{\partial #2}}
\newcommand{\dd}{\,\mathrm{d}}
\newcommand{\Real}{\mathbb{R}}
\newcommand{\Bi}{\mathrm{Bi}}
\newcommand{\Bimax}{\Bi_{\max}}
\newcommand{\Bibase}{\Bi_{\mathrm{base}}}

\newcommand{\Biedge}{\Bi_{\mathrm{edge}}}

\newcommand{\Tt}{T}
\newcommand{\xt}{x}
\newcommand{\yt}{y}
\newcommand{\ttil}{t}
\newcommand{\thb}{\bm{\theta}}
\newcommand{\F}{\mathbf{F}}
\newcommand{\Frel}{\mathbf{F}_{\mathrm{rel}}}
\newcommand{\Smat}{\mathbf{S}}
\newcommand{\lmin}{\lambda_{\min}}
\newcommand{\Cand}{\mathcal{C}}

\title{\textbf{Optimal Sensor Placement for Joint Estimation of Jet-Face and Side-Edge Heat-Transfer Coefficients in Jet Impingement Cooling}}
\author{Arijit Hazra\thanks{Corresponding author. \href{mailto:ahazra@iitpkd.ac.in}{ahazra@iitpkd.ac.in}}}
\author{Pradipan Maitra\thanks{\href{mailto:132403001@smail.iitpkd.ac.in}{132403001@smail.iitpkd.ac.in}}}
\author{Abhishek Srivastava\thanks{\href{mailto:abhiresearch24@gmail.com}{abhiresearch24@gmail.com}}}
\author{Arjun K S\thanks{\href{mailto:132614013@smail.iitpkd.ac.in}{132614013@smail.iitpkd.ac.in}}}
\affil{\small Department of Mechanical Engineering, Indian Institute of Technology Palakkad}
\date{}

\usepackage{float}
\usepackage{subcaption}
\usepackage{placeins}
\begin{document}

\sloppy
\maketitle

\begin{abstract}
The heat-transfer coefficient (HTC) under an impinging jet is commonly estimated from a few thermocouples inside the plate, with the HTC of the side edge prescribed. We examine what an incorrect prescribed value costs, whether the edge coefficient can be estimated jointly with the jet-face HTC, and where the thermocouples should be placed. For a slot jet cooling a steel plate, the jet-face HTC is modeled as a three-parameter Gaussian. Sensor layouts are optimized for single jets and a range of jets, using the Fisher information from finite-element sensitivities. Prescribing the edge coefficient 20\,\% too high causes a 3\,\% error in the jet-face HTC, compared with 0.2\,\% when both are estimated at \SI{0.5}{\kelvin} noise. At this noise level, one ten-sensor layout determines all four parameters within 5\,\% over 95.8\,\% of the considered range of peak and far-field HTC, whereas ten equally spaced sensors below the jet face achieve this nowhere. The optimized layouts place most sensors just below the jet face and one to four on the side edge near the bottom corner. For conjugate heat-transfer simulations with non-Gaussian profiles, estimating the edge coefficient keeps the HTC error of all tested layouts with unrestricted sensor positions within 1.3 percentage points of the best Gaussian fit, whereas prescribing it raises their error to at least 9.5\,\% in the worst case. The edge coefficient should therefore be estimated, not prescribed, with at least one sensor near the bottom corner of the edge.
\end{abstract}
\noindent\textbf{Keywords:} Inverse heat conduction; Jet impingement cooling; Heat-transfer coefficient; Optimal sensor placement; Fisher information; Parameter identifiability

\section*{Nomenclature}
\begingroup
\small
\setlength{\LTleft}{0pt}
\setlength{\LTright}{0pt}
\setlength{\LTpre}{0.4em}
\setlength{\LTpost}{0.6em}
\renewcommand{\arraystretch}{1.08}

\addtocounter{table}{-1}
\begin{longtable}{@{}>{\raggedright\arraybackslash}p{0.23\linewidth}>{\raggedright\arraybackslash}p{0.73\linewidth}@{}}
\textbf{Latin symbols} & \textbf{Definition} \\
\endfirsthead
\textbf{Latin symbols (continued)} & \textbf{Definition} \\
\endhead
$A$ & Sensor layout: set of $N$ selected candidate locations \\
$\Bi$ & Biot number of the jet face, $hL_x/k$ \\
$\Bimax,\ \Bibase$ & Peak (on the jet axis) and far-field Biot numbers of the Gaussian profile \\
$\Biedge$ & Biot number of the side edge, $h_{\mathrm{edge}}L_x/k$ \\
$\Cand$ & Candidate set; $\Cand_{\mathrm{FE}}$ mesh nodes off the jet face, $\Cand_{\mathrm{grid}}$ installation grid, $\Cand_{\mathrm{surf}}$ bottom face and side edge \\
$c_p$ & Specific heat capacity of the plate [$\mathrm{J\,kg^{-1}\,K^{-1}}$] \\
$d_i$ & Directional derivative of the D criterion for candidate $i$ (relaxed design) \\
$e_h,\ e_{\mathrm{level}},\ e_{\mathrm{shape}},\ e_{\mathrm{edge}}$ & Linearized relative errors of $h(x)$ (RMS), of its level $\bar h$, of its shape $h(x)-\bar h$, and of $h_{\mathrm{edge}}$ (\cref{eq:level_shape,eq:eh_eedge}) \\
$\F,\ \F_i$ & Fisher information matrix of a layout and of candidate $i$ \\
$\Frel$ & Relative Fisher information, $\mathbf{D}\F\mathbf{D}$ with $\mathbf{D}=\mathrm{diag}(|\theta_p|)$ \\
$h(x)$ & Local heat-transfer coefficient of the jet face [$\mathrm{W\,m^{-2}\,K^{-1}}$] \\
$\bar h$ & Mean of $h(x)$ over the jet face (level of the profile), $(k/L_x)\,\overline{\Bi}$ [$\mathrm{W\,m^{-2}\,K^{-1}}$] \\
$h_{\max},\ h_{\mathrm{base}}$ & Peak (on the jet axis) and far-field values of $h(x)$ in the Gaussian profile, $\Bimax k/L_x$ and $\Bibase k/L_x$ [$\mathrm{W\,m^{-2}\,K^{-1}}$] \\
$h_{\mathrm{edge}}$ & Heat-transfer coefficient of the side edge [$\mathrm{W\,m^{-2}\,K^{-1}}$] \\
$H$ & Nozzle-to-plate distance [$\mathrm{m}$] \\
$\mathbf{H}_i$ & Observation operator: evaluation of the temperature at sensor $i$ \\
$k$ & Thermal conductivity of the plate [$\mathrm{W\,m^{-1}\,K^{-1}}$] \\
$L_x,\ L_y$ & Half-width and thickness of the plate [$\mathrm{m}$] \\
$N$ & Number of sensors in a layout \\
$N_c,\ N_t$ & Number of candidate locations and of measurement times \\
$P$ & Number of estimated parameters (3 in Case~1, 4 in Case~2) \\
$Q$ & Number of parameter samples in a design \\
$Re$ & Jet Reynolds number \\
$r_A$ & Largest relative standard-deviation bound of layout $A$ (\cref{eq:r_w}) \\
$r_{\mathrm{all}}$ & All-node limit: $r$ with a sensor at every candidate (\cref{eq:r_all}) \\
$r_{\mathrm{LB}}(N),\ \underline{r}(N)$ & Lower bound for every $N$-sensor layout and its computed value (\cref{eq:r_lb,eq:r_lb_num}) \\
$\Smat,\ \Smat_A$ & Sensitivity matrix of all candidates and of layout $A$, $\partial\mathbf{T}_{\Cand}/\partial\thb$ \\
$\mathcal{S}_p$ & First-order Sobol' index of parameter $\theta_p$ (\cref{eq:sobol_index}) \\
$s_p$ & Sensitivity of the temperature to parameter $\theta_p$, $\partial T/\partial\theta_p$ \\
$t$ & Time; dimensionless, $\alpha t/L_x^2$, after Section~2.2 [$\mathrm{s}$] \\
$T,\ T_0,\ T_\infty$ & Plate, initial and jet (ambient) temperatures; dimensionless $T$ is $(T-T_\infty)/(T_0-T_\infty)$ [$\mathrm{K}$] \\
$\mathbf{T}_{\Cand},\ \mathbf{T}_A,\ T_{ik}^{\mathrm{obs}}$ & Predicted temperatures at all candidates and of layout $A$; observed temperature of sensor $i$ at time $t_k$ \\
$W$ & Slot width of the nozzle [$\mathrm{m}$] \\
$\mathbf{w},\ w_i$ & Relaxed design weights, $0\le w_i\le1$, $\sum_iw_i=N$ \\
$x,\ y$ & Coordinates along the plate from the jet axis and upward from the bottom face; dimensionless, divided by $L_x$ \\
$y_r$ & Plate aspect ratio, $L_y/L_x$ \\
\end{longtable}

\addtocounter{table}{-1}
\begin{longtable}{@{}>{\raggedright\arraybackslash}p{0.23\linewidth}>{\raggedright\arraybackslash}p{0.73\linewidth}@{}}
\textbf{Greek symbols} & \textbf{Definition} \\
\endfirsthead
\textbf{Greek symbols (continued)} & \textbf{Definition} \\
\endhead
$\alpha$ & Thermal diffusivity, $k/(\rho c_p)$ [$\mathrm{m^2\,s^{-1}}$] \\
$\Delta T_p$ & Sensitivity magnitude: RMS over the readings of the temperature change for a \SI{100}{\percent} change in $\theta_p$ [$\mathrm{K}$] \\
$\Delta T_{\mathrm{weak}}$ & The same along the weakest parameter combination of the all-candidate Fisher matrix [$\mathrm{K}$] \\
$\delta$ & Relative error of a fixed (assumed) $h_{\mathrm{edge}}$ \\
$\delta^*$ & Break-even error: fixing $h_{\mathrm{edge}}$ pays only if $|\delta|<|\delta^*|$ \\
$\epsilon_{ik}$ & Measurement noise of sensor $i$ at time $t_k$ \\
$\thb,\ \theta_p$ & Parameter vector of the jet-face profile (and $\Biedge$ in Case~2) and its components \\
$\thb_{\mathrm{ref}}$ & Reference parameters (Gaussian fit to the CFD coefficient) \\
$\Theta$ & Admissible parameter box \\
$\eta$ & Smoothing parameter of the MR objective (\cref{eq:r_lb_num}) \\
$\kappa$ & Condition number of $\Frel$ \\
$\rho$ & Density of the plate [$\mathrm{kg\,m^{-3}}$] \\
$\rho_{pq}$ & Correlation between the errors of the estimates of $\theta_p$ and $\theta_q$ (\cref{eq:corr}) \\
$\sigma$ & Width of the Gaussian profile (dimensionless) \\
$\sigma_n$ & Standard deviation of the measurement noise [$\mathrm{K}$] \\
$\bm{\Sigma}_A$ & Noise covariance of layout $A$, $\sigma_n^2\mathbf{I}$ \\
$\Phi$ & Mean-log-det design criterion (\cref{eq:ensemble_D}) \\
$\Omega$ & Modeled half cross-section, $[0,L_x]\times[0,L_y]$ \\
\end{longtable}

\addtocounter{table}{-1}
\begin{longtable}{@{}>{\raggedright\arraybackslash}p{0.23\linewidth}>{\raggedright\arraybackslash}p{0.73\linewidth}@{}}
\textbf{Subscripts and superscripts} & \textbf{Meaning} \\
\endfirsthead
\textbf{Subscripts and superscripts (continued)} & \textbf{Meaning} \\
\endhead
$\mathrm{base},\ \max$ & Far-field and peak values of the jet-face profile \\
$\mathrm{edge}$ & Side edge \\
$\mathrm{est},\ \mathrm{fix}$ & With $h_{\mathrm{edge}}$ estimated and with it fixed \\
$\mathrm{obs}$ & Observed (measured) \\
$\mathrm{ref}$ & Reference \\
$\mathrm{rel}$ & Relative (scaled by the parameter values) \\
$\hat{\ }$ & Estimate \\
\end{longtable}

\addtocounter{table}{-1}
\begin{longtable}{@{}>{\raggedright\arraybackslash}p{0.23\linewidth}>{\raggedright\arraybackslash}p{0.73\linewidth}@{}}
\textbf{Acronyms} & \textbf{Definition} \\
\endfirsthead
\textbf{Acronyms (continued)} & \textbf{Definition} \\
\endhead
A, D, E & Optimal-design criteria: trace of $\Frel^{-1}$, log-determinant of $\Frel$, smallest eigenvalue of $\Frel$ \\
CFD & Computational fluid dynamics \\
CHT & Conjugate heat transfer \\
CRLB & Cram\'er--Rao lower bound \\
FE, FEM & Finite element, finite element method \\
HTC & Heat-transfer coefficient \\
K & Criterion for comparison: condition number of $\Frel$ \\
MR & Min--max relative variance criterion: largest diagonal entry of $\Frel^{-1}$ \\
RMS & Root mean square \\
\end{longtable}
\endgroup

\section{Introduction}
Thermal management plays a critical role in determining the performance and service life of engineering systems, including gas-turbine blades \citep{han_recent_2004} and aircraft thermal-protection structures \citep{zhao_inverse_2025}, as well as product quality in manufacturing processes such as continuous metal casting \citep{sengupta_use_2005} and additive manufacturing \citep{hackenhaar_experimentalnumerical_2020}. Mean cooling rates alone can be misleading: a region receiving insufficient cooling may determine the peak temperature, while non-uniform cooling can generate substantial thermal gradients. These considerations highlight the importance of the spatial distribution of cooling, particularly in jet-impingement applications, which provide high heat-transfer rates over confined areas \citep{martin_heat_1977,viskanta_heat_1993,zuckerman_jet_2006}. Arrays of water jets, for example, are used to quench hot aluminum and steel plates \citep{nallathambi_estimation_2009,wang_experimental_2012}. The resulting local heat-transfer coefficient (HTC), denoted by $h(x)$, where $x$ represents the distance along the cooled surface from the jet axis, varies considerably along the surface. It typically peaks at the stagnation point and decreases along the wall jet, with its spatial distribution and magnitude depending on the Reynolds number, nozzle geometry, and nozzle-to-plate spacing \citep{jambunathan_review_1992,goldstein_streamwise_1986}. Accurate prediction of local temperatures and thermal stresses, as well as calibration of thermal models for design and digital-twin applications, therefore requires characterization of the spatially varying HTC rather than its mean value alone \citep{xue_realtime_2026}.

The local HTC is rarely measured directly. Optical methods require an unobstructed view of the cooled surface \citep{carlomagno_infrared_2010,ireland_liquid_2000}, which is often blocked by the nozzle, while surface-mounted gauges can disturb the flow \citep{childs_heat_1999}. Consequently, the HTC is typically inferred from transient temperature measurements obtained using a limited number of sensors embedded in or attached to the solid, by fitting a heat-conduction model to the measurements \citep{beck_inverse_1985,alifanov_inverse_1994,ozisik_inverse_2021,woodbury_inverse_2023,zhao_inverse_2025}. This approach has been applied to jet impingement \citep{sagheby_experimental_2009,hong_selfscaling_2023}, water-jet quenching \citep{nallathambi_estimation_2009,wang_experimental_2012}, and industrial spray and jet cooling \citep{bohacek_inverse_2026}. However, the underlying inverse problem is ill-posed because heat conduction smooths the boundary signal, allowing substantially different HTC profiles to produce nearly identical temperature responses within the solid \citep{gomez_inaccuracies_2022}. Consequently, the accuracy and resolution of the recovered HTC depend strongly on measurement noise and sensor placement \citep{ozisik_inverse_2021,fuchs_theoretical_2015}. Despite the importance of sensor placement, locations in reported applications are often selected based on practical experience rather than systematic optimization \citep{bohacek_inverse_2026}.

Inverse heat-conduction analyses also generally assume that several quantities influencing heat transfer are known exactly, including the thermal properties of the solid \citep{blackwell_technique_2010,bohacek_inverse_2026} and the boundary conditions on surfaces other than the one being investigated. These surfaces are either assumed to be insulated \citep{nabbout_study_2025} or assigned prescribed boundary parameters, such as a heat-transfer coefficient or emissivity \citep{hong_selfscaling_2023,ryfa_retrieving_2011,bohacek_inverse_2026,wang_experimental_2012,kadam_inverse_2020,xiong_simultaneous_2021}. Errors in these prescribed quantities can bias the estimation of the target parameter \citep{gomez_inaccuracies_2022}, as the inverse solver may compensate for the discrepancy by adjusting the quantity being estimated. The heat-transfer coefficient of the side edge, $h_{\mathrm{edge}}$, is a case in point. Heat loss through the side edge influences the temperature field in the far-field region, where the jet-face HTC approaches its nearly constant baseline value. Consequently, an error in the assumed $h_{\mathrm{edge}}$ can be compensated for by an adjustment of the estimated $h(x)$, allowing a biased HTC profile to reproduce the measured temperatures reasonably well.

Experimental design for inverse heat-conduction problems has primarily focused on estimating the HTC or a single unknown boundary condition. Previous studies have investigated the effects of the time step and the number of unknowns \citep{sagheby_experimental_2009}, sensor depth \citep{fuchs_theoretical_2015}, and the number and spacing of sensors \citep{helmig_estimating_2020}. Our earlier work considered robust sensor placement for HTC estimation \citep{maitra_robust_2026}. Simultaneous estimation of multiple boundary-related quantities has also been investigated. For example, previous studies have considered the HTC together with the reference or fluid temperature of the same surface \citep{kadam_inverse_2020,xiong_simultaneous_2021}. Yang et al. \citep{yang_simultaneous_2014} simultaneously estimated the HTC on the jet-cooled outer surface and the heat flux on the opposite, inner surface of a curved plate under steady-state conduction. Using simulated temperature measurements from 60 sensors along each surface, they reported comparable estimation errors when the sensors were relocated from the surfaces into the plate, for noise-free data. However, these studies did not address the optimal placement of a limited number of sensors for distinguishing multiple unknown boundary quantities. To our knowledge, whether a limited number of interior temperature measurements in a transient experiment can distinguish the spatially varying HTC of the jet face from the heat-transfer coefficient of another surface, and how the sensors should be positioned to achieve this, remains unexplored.

Uniform spacing is straightforward to implement and provides even geometric coverage, but even coverage does not necessarily imply uniform information. Closely spaced sensors may record highly correlated thermal responses, such that additional sensors provide diminishing informational gains \citep{helmig_estimating_2020}. Meanwhile, locations that provide distinct sensitivities to the peak, width, and baseline of the HTC profile, or that help distinguish jet-face cooling from side-edge cooling, may remain unobserved. Consequently, a limited sensor budget should be allocated to locations that provide complementary information about the unknown parameters. When estimating the jet-face HTC alone, this suggests combining measurements near the jet axis, around the shoulder of the HTC profile, and in the far-field region rather than distributing sensors uniformly. However, identifying sensor locations that distinguish the contribution of the far-field jet-face HTC $h(x)$ from that of the side-edge heat-transfer coefficient $h_{\mathrm{edge}}$ is not straightforward, since both contribute to cooling the plate in the far-field region.

Optimal experimental design provides a systematic framework for selecting informative sensor configurations. It quantifies the information provided by measurements at candidate locations through their sensitivities to the unknown parameters, and evaluates sensor configurations according to the expected accuracy of parameter estimation \citep{atkinson_optimum_1992,fedorov_theory_1972,kay_fundamentals_1993}. An informative configuration combines measurements with complementary sensitivities to the unknown parameters. This is essential for distinguishing $h_{\mathrm{edge}}$ from the far-field component of the jet-face HTC, since both influence the temperature field in the same region. The Fisher information also provides a local assessment of parameter identifiability and, through the Cramér--Rao lower bound, quantifies the minimum achievable estimation uncertainty under the assumed statistical model \citep{kay_fundamentals_1993,raue_structural_2009}. These methods are well established for systems governed by partial differential equations \citep{ucinski_optimal_2004,alexanderian_optimal_2021} and can therefore be applied to the transient heat-conduction problem considered here.

However, the optimal sensor configuration depends on the true parameter values, which are unavailable at the time of sensor installation. A configuration optimized for a nominal jet may become less informative when the actual jet has a different intensity or spatial distribution, or when the side-edge heat loss differs from the assumed value. Robust design strategies address this parameter uncertainty by optimizing sensor configurations over a range of plausible operating conditions, either in an average or worst-case sense \citep{pronzato_robust_1985,attia_robust_2025}.

We study these problems for a slot jet cooling a plate whose side edge loses heat by convection, while the bottom face is insulated. The local jet-face HTC is represented by a Gaussian profile with three parameters: peak value, width, and far-field level. This parameterization reduces the dimensionality of the estimation problem while providing a compact representation of the spatial HTC distribution. The side-edge heat-transfer coefficient, $h_{\mathrm{edge}}$, is either assumed known, as is common in inverse heat-transfer studies, or estimated as a fourth unknown. The sensor configurations are designed for this Gaussian profile, whereas the actual HTC distribution may deviate from it. We therefore also test them on temperature fields from coupled computational fluid dynamics and conjugate heat transfer (CFD--CHT) simulations, whose HTC distributions are not exactly Gaussian. Such tests under model-form discrepancy have, to our knowledge, received little attention for optimized sensor configurations.

To estimate these unknowns reliably from a limited number of temperature measurements, we use parameter sensitivities to design informative sensor configurations over a range of plausible operating conditions. The optimal-design framework considers four criteria—D-, A-, and E-optimality, together with a criterion based on the largest relative parameter variance—and constructs robust layouts for both average and worst-case performance. The designs are obtained by continuous relaxation, followed by rounding to a discrete layout and exchange of single sensors. The relaxation also provides a theoretical bound on the performance of any layout with the same number of sensors \citep{kiefer_equivalence_1960,frank_algorithm_1956}. Greedy selection, which adds one sensor at a time, is included as a simpler alternative, and its layouts are compared with these designs. Three candidate sensor sets are investigated: all mesh nodes, a subset forming a grid of practically installable positions, and locations on the bottom face and side edge where thermocouples can be attached without drilling. Equally spaced sensor configurations serve as the baseline throughout.

Each sensor design is evaluated through three complementary exercises. First, repeated parameter estimations using noisy synthetic temperature measurements assess whether the predicted estimation accuracy is realized in practice. Second, estimation with an incorrectly specified side-edge heat-transfer coefficient quantifies the bias introduced by treating this coefficient as known. Third, independent numerical simulations are used to assess the performance of the designed layouts under conditions that depart from the assumptions of the design model.

This paper builds on our earlier work. \citet{hazra_pinnbased_2026} estimated constant and spatially varying HTCs from thermocouple measurements using a physics-informed neural network, representing the spatially varying HTC by a second-degree polynomial and identifying systematic sensor placement as an important direction for further study. The slot-jet configuration and CFD data considered here are based on \citet{maitra_generalized_2026}. In one test case, that study also found that four sensors in a single row below the jet face could not separate the jet-face HTC from the side-edge coefficient. \citet{maitra_robust_2026} introduced robust sensor placement for the estimation of the jet-face HTC alone. The present study extends these investigations by treating the side-edge heat-transfer coefficient, $h_{\mathrm{edge}}$, as an additional unknown and examining whether it can be distinguished from the spatially varying jet-face HTC, and which sensor locations enable this distinction.

The main contributions of this work are:
\begin{enumerate}[label=(\roman*)]
\item a comparison of the estimation errors arising from assuming a known side-edge heat-transfer coefficient and estimating it jointly with the jet-face HTC, examining the bias caused by an incorrect assumed value against the increased estimation variance associated with joint estimation;
\item an assessment of the joint identifiability of the jet-face HTC and side-edge heat-transfer coefficient over a range of plausible parameter values and measurement-noise levels. The analysis identifies the spatial regions where sensor measurements provide sufficient information to distinguish the two unknowns, and assesses the predicted estimation limits through nonlinear parameter estimation;

\item certified optimal and robust sensor layouts for three placement constraints: unrestricted placement at interior mesh nodes, placement on a grid of installable positions, and placement on the accessible surfaces of the plate alone, together with the number of sensors required for joint estimation;

\item an independent validation of the designed layouts using conjugate CFD--CHT data, which tests their performance when the actual HTC distributions deviate from the assumed Gaussian representation and edge cooling is either prescribed or computed directly by the CFD.

\end{enumerate}

\Cref{sec:problem} formulates the inverse estimation and sensor-placement problems; \Cref{sec:identifiability} presents the identifiability analysis and optimal-design methods; and \Cref{sec:setup} describes the numerical setup. \Cref{sec:results} presents and discusses the results, and \Cref{sec:conclusions} concludes the paper.

\section{Problem formulation}
\label{sec:problem}
This section formulates the transient heat-conduction problem and its associated inverse problem, in which the spatially varying jet-face HTC and the side-edge heat-transfer coefficient are inferred from a limited number of temperature measurements. The formulation also establishes the admissible sensor locations and the parameterization used for the subsequent identifiability and optimal-design analyses.

\subsection{Physical problem and forward model}
\label{subsec:forward}
\begin{figure}[tbp]
\centering
\includegraphics{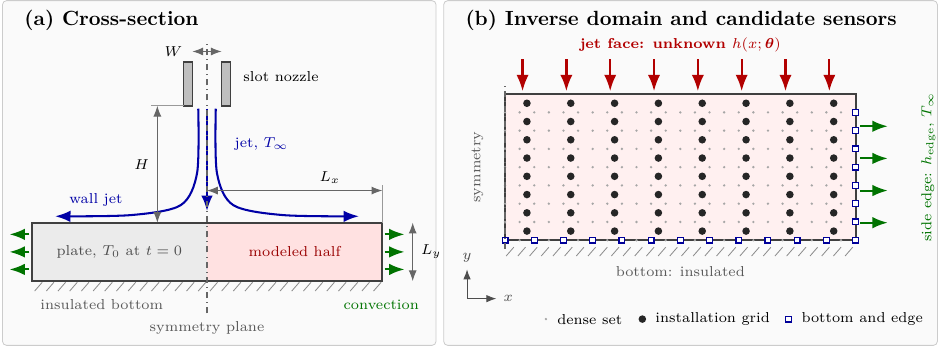}
\caption{Physical configuration and inverse domain. \textbf{(a)} Full plate beneath the slot jet, with the modeled half-domain shaded (schematic, not to scale). \textbf{(b)} Modeled half-domain showing the boundary conditions and three candidate sensor sets, defined in \cref{subsec:configuration}.}
\label{fig:configuration}
\end{figure}

We consider the slot-jet configuration studied by \citet{maitra_generalized_2026}. A slot jet issuing at a fluid temperature of $T_\infty$ impinges normally on a homogeneous metal plate initially maintained at a uniform temperature $T_0$ (\Cref{fig:configuration}a). Following impingement, the jet spreads along the plate as a wall jet, producing a spatially varying heat-transfer coefficient, $h(x)$, that attains its maximum beneath the jet and decreases toward a lower far-field value. Heat loss from the side edges is modeled through a constant heat-transfer coefficient, $h_{\mathrm{edge}}$, while the bottom face is assumed to be adiabatic. Radiative heat transfer is neglected in the present model. The effects of radiation and heat exchange through the bottom face are left for future investigation.

The slot and plate extend over a spanwise length much greater than the slot width $W$. Accordingly, we assume spanwise uniformity and neglect variations in the spanwise direction, reducing the flow and heat-conduction problems to two dimensions. Symmetry about the jet mid-plane then allows us to consider only the half cross-section $\Omega=[0,L_x]\times[0,L_y]$, with $x$ measured along the plate from the jet axis and $y$ measured upward from the bottom face (\Cref{fig:configuration}b). This two-dimensional reduction is exact under the assumed spanwise-invariant configuration. Assuming constant and known thermal conductivity $k$, density $\rho$, and specific heat capacity $c_p$, the transient temperature field $T(x,y,t)$ in the plate satisfies
\begin{align}
	\rho c_p\pd{T}{t} &= k\Bigl(\pd{^2T}{x^2}+\pd{^2T}{y^2}\Bigr)
	&& \text{in } \Omega,\quad t>0, \\
	-k\pd{T}{y} &= h(x;\thb)(T-T_\infty)
	&& \text{on the jet face } y=L_y, \\
	-k\pd{T}{x} &= h_{\mathrm{edge}}(T-T_\infty)
	&& \text{on the side edge } x=L_x, \\
	\pd{T}{y} &= 0
	&& \text{on the bottom face } y=0, \\
	\pd{T}{x} &= 0
	&& \text{on the symmetry plane } x=0,
\end{align}
with the initial condition $T=T_0$ at $t=0$. Here, $\thb$ collects the parameters defining the assumed profile of $h$ (\cref{subsec:representations}).

Introducing the dimensionless variables
\[
\xt=\frac{x}{L_x},\qquad
\yt=\frac{y}{L_x},\qquad
\ttil=\frac{\alpha t}{L_x^2},\qquad
\Tt=\frac{T-T_\infty}{T_0-T_\infty},
\]
where $\alpha=k/(\rho c_p)$, and retaining the same symbols for the dimensionless variables, the governing equations become
\begin{align}
	\pd{\Tt}{\ttil} &= \pd{^2\Tt}{\xt^2}+\pd{^2\Tt}{\yt^2}
	&& \text{in } (0,1)\times(0,y_r), \label{eq:pde}\\
	\pd{\Tt}{\yt} + \Bi(\xt;\thb)\Tt &= 0
	&& \text{on } \yt=y_r, \\
	\pd{\Tt}{\xt} + \Biedge\Tt &= 0
	&& \text{on } \xt=1, \\
	\pd{\Tt}{\yt} &= 0
	&& \text{on } \yt=0, \label{eq:bot}\\
	\pd{\Tt}{\xt} &= 0
	&& \text{on } \xt=0,
\end{align}
with the initial condition $\Tt=1$ at $\ttil=0$. Here, $y_r=L_y/L_x$ is the dimensionless plate height, and the Biot numbers are defined as
\[
\Bi(\xt;\thb)=\frac{h(\xt;\thb)L_x}{k},
\qquad
\Biedge=\frac{h_{\mathrm{edge}}L_x}{k}.
\]

\subsection{Inverse problem, parameterization, and sensor candidates}
\label{subsec:representations}

We consider two inverse-problem configurations. In Case~1, only the spatially varying jet-face HTC is unknown, whereas in Case~2, both the jet-face HTC and the side-edge heat-transfer coefficient are estimated simultaneously. In both cases, the unknown parameters are inferred from transient temperature measurements by fitting the forward model of \cref{subsec:forward} to observations at selected locations in the plate \citep{maitra_generalized_2026}.

Let $\Cand$ denote the finite set of admissible sensor locations, and let $A\subseteq\Cand$ denote an installed sensor set. At observation time $t_k$, the temperature measured at candidate location $i$ is
\begin{align}
	T_{ik}^{\mathrm{obs}}=\mathbf{H}_i\Tt(\thb,t_k)+\epsilon_{ik},\qquad i\in A,
\end{align}
where $\mathbf{H}_i$ is the observation operator that extracts the temperature at sensor location $i$, and $\epsilon_{ik}$ represents measurement error. We assume independent, zero-mean Gaussian errors with standard deviation $\sigma_n$. For a fixed layout $A$, the parameter estimate is obtained by minimizing the weighted temperature misfit within wide limits on the parameters (\cref{subsec:validation}):
\begin{align}
	\hat\thb=\operatorname*{arg\,min}_{\thb}\ \tfrac12\bigl\|\bm{\Sigma}_A^{-1/2}\bigl[\mathbf{T}_A(\thb)-\mathbf{T}_A^{\mathrm{obs}}\bigr]\bigr\|_2^2,\qquad \bm{\Sigma}_A=\sigma_n^2\mathbf{I}.
\end{align}
Here, $\mathbf{T}_A(\thb)$ and $\mathbf{T}_A^{\mathrm{obs}}$ are the predicted and observed temperature vectors, respectively, assembled over all sensors in $A$ and all observation times.

Thermal diffusion smooths the boundary signal, so different boundary profiles can produce similar temperature histories. Consequently, a finite number of temperature measurements can constrain only a limited number of features of a boundary coefficient stably. \Citet{maitra_generalized_2026} represented $\Bi(\xt)$ by a distributed piecewise-linear profile and used regularization to stabilize its reconstruction. Here, we instead restrict the coefficient to a low-dimensional parametric profile and do not introduce an explicit regularization term in the inverse objective. This reduces the number of unknowns and allows the information available from the measurements to be assessed through the sensor locations. More flexible representations, such as piecewise-linear or neural profiles, may require regularization or prior information to obtain stable reconstructions and are left for future work.

Since $L_x$ and $k$ are known, estimating the Biot number is equivalent to estimating the heat-transfer coefficient. We therefore formulate the inverse problem in terms of $\Bi$ \citep{maitra_generalized_2026}. We represent the jet-face coefficient by a Gaussian profile centered at the known jet position. This compact parameterization describes the peak, characteristic width, and far-field level of the local cooling profile; it is not intended as a universal jet-impingement correlation \citep{martin_heat_1977,goldstein_streamwise_1986,jambunathan_review_1992,zuckerman_jet_2006}:
\begin{align}
	\Bi(\xt;\thb)=\Bibase+(\Bimax-\Bibase)\exp\bigl[-(\xt/\sigma)^2\bigr],
	\label{eq:gaussian}
\end{align}
where $\Bimax$ is the peak value on the jet axis, $\sigma$ is a characteristic width parameter, and $\Bibase$ is the far-field level. In Case~1, $\thb=(\sigma,\Bimax,\Bibase)$, whereas in Case~2, $\Biedge$ is added as a fourth parameter. The bottom face is assumed to be adiabatic in both cases.

Because the true parameters are unknown when the sensors are installed, we represent their plausible ranges by $\Theta$ and a finite, space-filling ensemble $\{\thb_q\}_{q=1}^{Q}\subset\Theta$. Each candidate sensor is evaluated at every sample, and layouts are designed either for the worst case or for the average over the samples (\cref{subsec:design}). Thus, the design accounts for a range of plausible profiles rather than relying on a single nominal parameter value.

We consider three candidate sets $\Cand$, corresponding to three measurement situations: (i) sensors placed at practically arbitrary locations within the plate, away from the jet-cooled face, represented by a dense set of points ($\Cand_{\mathrm{FE}}$); (ii) sensors placed at the positions of a fixed installation grid ($\Cand_{\mathrm{grid}}$); and (iii) thermocouples mounted on the bottom face and side edge without drilling ($\Cand_{\mathrm{surf}}$). The three candidate sets are defined in detail in \cref{subsec:configuration}.

The sensor layout is selected prior to the experiment, based on the prescribed ranges of the unknown jet-face and side-edge coefficients. The objective is to identify sensor locations that provide sufficient information to estimate these coefficients accurately.

\section{Sensitivities, identifiability and sensor design}
\label{sec:identifiability}

The sensor-placement problem in \Cref{sec:problem} depends on whether candidate locations provide sufficiently strong and distinguishable temperature responses to changes in the unknown parameters. We quantify these responses through temperature sensitivities, which provide the basis for assessing parameter identifiability and designing sensor layouts.

\subsection{Sensitivity analysis}
\label{subsec:sens_eq}

The sensitivity information used throughout \Cref{sec:identifiability} is collected in the Jacobian of the predicted temperature measurements with respect to the unknown parameters:
\begin{align}
    \Smat(\thb)=\pd{\mathbf{T}_{\Cand}}{\thb}
    \in\Real^{N_tN_c\times P},
\end{align}
where $\mathbf{T}_{\Cand}$ collects the predicted temperature histories at all $N_c$ candidate locations over the $N_t$ observation times, and $P$ is the number of unknown parameters. The block $\Smat_i\in\Real^{N_t\times P}$ contains the sensitivity history at candidate location $i$. These sensitivities are computed as follows.

\paragraph{Sensitivity equations.}
Differentiating the governing equations in \crefrange{eq:pde}{eq:bot} with respect to $\theta_p$ and defining the temperature-sensitivity field as $s_p=\partial\Tt/\partial\theta_p$ gives the forward sensitivity problem:
\begin{align}
    \pd{s_p}{\ttil}&=\nabla^2s_p, &
    \pd{s_p}{\yt}+\Bi\,s_p&=-\pd{\Bi}{\theta_p}\,\Tt
    \quad \text{on } \yt=y_r, \\
    \pd{s_p}{\xt}+\Biedge\,s_p&=-\delta_{p,\mathrm{edge}}\,\Tt
    \quad \text{at } \xt=1, &
    \pd{s_p}{\yt}&=0
    \quad \text{at } \yt=0. \nonumber
\end{align}
At the symmetry plane, $\partial s_p/\partial\xt=0$, and $s_p=0$ at $\ttil=0$ because the initial temperature is independent of $\thb$. Here, $\delta_{p,\mathrm{edge}}=1$ only when $\theta_p=\Biedge$ and is zero otherwise. The adiabatic bottom boundary introduces no sensitivity source. Thus, each parameter generates a sensitivity source through its corresponding boundary condition: the jet-face parameters through $\partial\Bi/\partial\theta_p$ and the edge coefficient through the side-edge condition.

\paragraph{Finite-element sensitivities.}
We discretize the forward and sensitivity equations using linear Lagrange elements in space and backward Euler in time. At a given parameter value, the resulting discrete forward sensitivity system has the same coefficient matrix as the forward time-stepping system. The additional sensitivity forcing enters through boundary source terms. For a jet-face parameter, the source term is
$-\int_{\Gamma_{\mathrm{top}}}(\partial\Bi/\partial\theta_p)\,\Tt^{\,n+1}v\,\dd s$,
whereas for $\Biedge$ it is
$-\int_{\Gamma_{\mathrm{edge}}}\Tt^{\,n+1}v\,\dd s$.
Thus, one forward sensitivity solve per parameter yields the sensitivity field throughout the domain, including at every candidate location. This makes the approach efficient when the number of unknown parameters is small and the candidate set is large. The sensitivity solves were verified against central finite differences; the discrete formulation and verification are presented in \cref{app:fem_sens,app:verification}.

\subsection{Fisher information and identifiability}

The temperature sensitivities quantify how the predicted measurements respond to changes in the unknown parameters. We use them to construct the Fisher information matrix, assess local parameter identifiability and estimation precision, and compare the consequences of fixing the side-edge coefficient with those of estimating it jointly with the jet-face parameters. For a sensor set $A$, assume zero-mean Gaussian observation errors with covariance $\bm{\Sigma}_A$. Linearizing the predicted measurements about $\thb$ gives
\[
\mathbf{T}_A(\thb+\delta\thb)\approx
\mathbf{T}_A(\thb)+\Smat_A\delta\thb,
\]
where $\Smat_A=\partial\mathbf{T}_A/\partial\thb$. The Fisher information matrix is then given by the sensitivity Gram matrix
\begin{align*}
	\F_A=\Smat_A^\top\bm{\Sigma}_A^{-1}\Smat_A.
\end{align*}
For independent measurements with a common standard deviation $\sigma_n$, the information adds across sensors:
\begin{align}
	\F_A(\thb)=\sigma_n^{-2}\sum_{i\in A}\Smat_i^\top\Smat_i
	=\sum_{i\in A}\F_i .
\end{align}
Here, $\F_i=\sigma_n^{-2}\Smat_i^\top\Smat_i$ is the contribution from candidate $i$. For Gaussian errors with parameter-independent covariance, $\F_A$ is the expected Hessian of the negative log-likelihood. When $\F_A$ is nonsingular, the Cramér--Rao inequality for unbiased estimators gives $\mathrm{Cov}(\hat\thb)\succeq\F_A^{-1}$ under the usual regularity assumptions \citep{kay_fundamentals_1993}. When temperatures are nondimensionalized by $T_0-T_\infty$, the noise standard deviation becomes $\sigma_n/(T_0-T_\infty)$. These measures describe local, linearized identifiability for a given parameter point and layout; they do not establish global structural identifiability of the nonlinear inverse problem \citep{raue_structural_2009}.

To compare parameters with different scales, we use the relative Fisher matrix $\Frel=\mathbf{D}\F_A\mathbf{D}$, where $\mathbf{D}=\mathrm{diag}(|\theta_p|)$. Its inverse gives the Cram\'er--Rao lower bound (CRLB) on the relative standard deviations,
\begin{align*}
	\frac{\mathrm{std}(\hat\theta_p)}{|\theta_p|}
	\ge
	\bigl[(\Frel^{-1})_{pp}\bigr]^{1/2}
	\eqqcolon r_p.
\end{align*}
The off-diagonal entries of the same inverse give the correlation between the errors of two estimates at this bound,
\begin{align}
	\rho_{pq}=\frac{(\Frel^{-1})_{pq}}{r_p\,r_q}.
	\label{eq:corr}
\end{align}
A negative $\rho_{pq}$ means that an overestimate of one parameter tends to be compensated by an underestimate of the other. As $|\rho_{pq}|\to1$, the data determine only a combination of the two parameters and not each one separately. A value near $\pm1$ does not by itself imply poor estimates, because $r_p$ and $r_q$ can remain small when the signal is strong.

The bound $r_p$ depends on both the magnitude of the sensitivity to $\theta_p$ and its distinguishability from the sensitivities to the other parameters. Let
\[
	\mathbf{a}_p=\frac{|\theta_p|}{\sigma_n}\,\Smat_{:,p}
\]
denote the relative sensitivity to parameter $p$, stacked over all sensors in $A$ and all observation times, so that $(\Frel)_{pq}=\mathbf{a}_p^\top\mathbf{a}_q$. By the Schur complement, the information available about $\theta_p$ after accounting for the other parameters is
\[
	\frac{1}{(\Frel^{-1})_{pp}}
	=\|\mathbf{a}_p\|^2-\|\mathbf{P}_{-p}\mathbf{a}_p\|^2
	=\|\mathbf{a}_p\|^2\sin^2\varphi_p,
\]
where $\mathbf{P}_{-p}$ is the orthogonal projection onto the span of their sensitivities $\{\mathbf{a}_q\}_{q\neq p}$ and $\varphi_p$ is the angle between $\mathbf{a}_p$ and this span. This gives
\begin{align}
	r_p=\frac{r_p^{0}}{\sin\varphi_p},
	\qquad
	r_p^{0}=(\Frel)_{pp}^{-1/2}=\frac{\sigma_n}{|\theta_p|\,\|\Smat_{:,p}\|}.
	\label{eq:rp_angle}
\end{align}
Here, $r_p^{0}$ is the bound when the other parameters are known, whereas $1/\sin\varphi_p$ quantifies the loss of precision caused by estimating them jointly; its square is the variance inflation factor of regression analysis \citep{marquardt_generalized_1970,belsley_regression_2004}. For two parameters, $\sin^2\varphi_p=1-c^2$, where $c$ is the cosine between $\mathbf{a}_1$ and $\mathbf{a}_2$, the layout counterpart of the pointwise cosine in \cref{eq:sens_cos} below. Nearly parallel sensitivities do not by themselves make a parameter poorly determined. At $c=0.9975$ the inflation is about $14$, so $r_p^{0}=0.1\,\%$ gives $r_p\approx1.4\,\%$, while $r_p^{0}=1\,\%$ gives $r_p\approx14\,\%$. Because the outcome depends on both factors, we classify by $r_p$ rather than by a measure of collinearity such as the condition number of $\Frel$.

We classify a parameter point as strong when the largest relative standard-deviation bound is below $5\,\%$, weak when it is at least $5\,\%$ but below $25\,\%$, and poor when it is at least $25\,\%$. These thresholds are working criteria rather than tolerances derived from a specified application requirement. For maps over two varying parameters, we report the worst case over the remaining (hidden) parameters. With one hidden parameter, it is taken over a regular grid; with two, over a scrambled Sobol' set \citep{sobol_distribution_1967} together with the four corners of their range, because the worst case often lies at the edge of the range.

Uncertainty in the individual parameters does not necessarily translate into comparable uncertainty in the reconstructed profile (\cref{subsec:res_joint}). Using the delta method, the profile variance at position $\xt$ is
\begin{align*}
	\mathrm{var}\,\Bi(\xt)\approx
	\mathbf{g}(\xt)^\top\mathrm{Cov}(\hat\thb)\,\mathbf{g}(\xt),
	\qquad
	\mathbf{g}(\xt)=
	\frac{\partial\Bi(\xt;\thb)}{\partial\thb}.
\end{align*}
Replacing the covariance by its lower bound gives the profile-variance bound
\[
	v(\xt)=\mathbf{g}(\xt)^\top\F_A^{-1}\,\mathbf{g}(\xt).
\]
The relative standard deviations and profile errors predicted in \cref{sec:results} are such bounds.

To summarize profile uncertainty across the parameter maps, we introduce the following measures. With $\langle\cdot\rangle$ the average over the jet face, $\xt\in[0,1]$, the \emph{level} of the profile is its mean $\overline{\Bi}=\langle\Bi\rangle$, and its \emph{shape} is the deviation $\Bi(\xt)-\overline{\Bi}$ from that mean. The squared relative errors of the level and the shape are
\begin{align}
	e_{\mathrm{level}}^2=\frac{\langle\mathbf{g}\rangle^\top\F_A^{-1}\langle\mathbf{g}\rangle}{\overline{\Bi}^{\,2}},
	\qquad
	e_{\mathrm{shape}}^2=\frac{\bigl\langle(\mathbf{g}-\langle\mathbf{g}\rangle)^\top\F_A^{-1}(\mathbf{g}-\langle\mathbf{g}\rangle)\bigr\rangle}{\overline{\Bi}^{\,2}},
	\label{eq:level_shape}
\end{align}
and those of the whole profile and of the edge coefficient are
\begin{align}
	e_{h}^2=\frac{\langle v\rangle}{\overline{\Bi}^{\,2}}=e_{\mathrm{level}}^2+e_{\mathrm{shape}}^2,
	\qquad
	e_{\mathrm{edge}}^2=\frac{\bigl(\F_A^{-1}\bigr)_{\mathrm{edge},\mathrm{edge}}}{\Biedge^2}.
	\label{eq:eh_eedge}
\end{align}
The shape error is divided by the mean and not by the size of the shape, which vanishes for a nearly flat profile. Relative errors are the same for $h$ and $\Bi$; the mean coefficient of the jet face is $\bar h=(k/L_x)\,\overline{\Bi}$.

The maps in \cref{sec:results} show, at each parameter point, the maximum noise level for which the worst relative standard-deviation bound remains below $5\,\%$. Since the bound scales linearly with $\sigma_n$, a point whose worst relative bound is $r$ at the reference noise level $\sigma_0=\SI{0.5}{\kelvin}$ remains strongly identifiable up to
\[
\sigma_{\mathrm{tol}}=0.05\,\sigma_0/r.
\]
We also classify the maps by the quantities of interest instead of the individual parameters, applying the same $5\,\%$ threshold to $e_h$ and $e_{\mathrm{edge}}$ (\cref{eq:eh_eedge}).

The sensitivity maps in \cref{fig:sens_fields} characterize the information available at individual candidate locations before they are assembled into sensor layouts. Define the relative temperature sensitivity \citep{beck_parameter_1977}
\begin{align*}
	\delta T_p(\mathbf{x},t)=
	\theta_p\,\frac{\partial T(\mathbf{x},t)}{\partial\theta_p}
	=(T_0-T_\infty)\,\theta_p\,s_p,
\end{align*}
which represents the first-order temperature change, in kelvin, associated with a relative perturbation of unity in $\theta_p$. Following the practical identifiability analysis of \citet{brun_practical_2001}, we collect the $N_t=120$ readings of one location in the vector $\delta\mathbf{T}_p(\mathbf{x})=[\delta T_p(\mathbf{x},t_1),\dots,\delta T_p(\mathbf{x},t_{N_t})]^\top$ and use two measures: its RMS magnitude, and the absolute cosine between the histories of two parameters,
\begin{align}
	\Delta T_p(\mathbf{x})&=\frac{\|\delta\mathbf{T}_p(\mathbf{x})\|}{\sqrt{N_t}},
	\label{eq:sens_rms}\\
	c_{pq}(\mathbf{x})&=
	\frac{\bigl|\delta\mathbf{T}_p(\mathbf{x})^\top\delta\mathbf{T}_q(\mathbf{x})\bigr|}
	{\|\delta\mathbf{T}_p(\mathbf{x})\|\,\|\delta\mathbf{T}_q(\mathbf{x})\|}.
	\label{eq:sens_cos}
\end{align}
A large $\Delta T_p$ indicates a strong temperature response to parameter $\theta_p$, whereas $c_{pq}\to1$ indicates that the two sensitivity histories are nearly parallel. Thus, a sensor at that location alone cannot distinguish changes in the two parameters. Both measures follow from the relative Fisher block of a candidate $i$ at $\mathbf{x}$,
\[
	(\mathbf{F}_{\mathrm{rel},i})_{pq}
	=\frac{\delta\mathbf{T}_p(\mathbf{x})^\top\delta\mathbf{T}_q(\mathbf{x})}{\sigma_n^2}.
\]
Its diagonal entries are $N_t\,\Delta T_p^2/\sigma_n^2$, and $c_{pq}$ is the absolute value of its normalized off-diagonal entry.
Since Fisher information is additive across sensors, these maps show where measurements contribute information and which parameter pairs they help distinguish. To identify candidate locations that are informative about the weakest relative-parameter direction, let $\mathbf{v}$ be the unit eigenvector associated with the smallest eigenvalue of the relative Fisher matrix formed from all candidates. The weak-direction sensitivity map is
\begin{align}
	\Delta T_{\mathrm{weak}}(\mathbf{x})
	=\frac{1}{\sqrt{N_t}}\,\Bigl\|\sum_p v_p\,\delta\mathbf{T}_p(\mathbf{x})\Bigr\|
	=\sigma_n\sqrt{\frac{\mathbf{v}^\top\mathbf{F}_{\mathrm{rel},i}\,\mathbf{v}}{N_t}}.
	\label{eq:sens_weak}
\end{align}
Large values of $\Delta T_{\mathrm{weak}}$ identify locations that are sensitive to the weakest relative-parameter direction and can therefore contribute to improving the worst relative CRLB when added to a layout. Up to a constant factor, and provided that the smallest eigenvalue is simple, $\Delta T_{\mathrm{weak}}^2$ is the first-order gain in $\lmin(\Frel)$, the E-optimality objective (\cref{subsec:design}), from adding measurement weight at $\mathbf{x}$. The other criteria have analogous maps, given by the first-order gain in their own objectives.

\paragraph{Cost of a fixed side-edge coefficient.}
In Case~2, the side-edge coefficient $\theta_\ell=\Biedge$ is estimated jointly with the jet-face parameters. Suppose instead that it is fixed at $\theta_\ell(1+\delta)$, where $\delta$ is the relative error of the assumed value; the absolute error is then $\Delta\theta_\ell=\theta_\ell\delta$. Linearization gives the bias in the jet-face parameters as \citep{brun_practical_2001}
\begin{align}
	\delta\thb_r\approx
	-\F_{rr}^{-1}\F_{r\ell}\,\Delta\theta_\ell .
	\label{eq:bias}
\end{align}
Here, $r$ denotes the jet-face parameters, and $\F_{rr}$ and $\F_{r\ell}$ are blocks of the joint Fisher matrix. The bias of the profile is proportional to $\delta$,
\[
	\mathbf{g}_r(\xt)^\top\delta\thb_r=\delta\,b(\xt),
	\qquad
	b(\xt)=-\theta_\ell\,\mathbf{g}_r(\xt)^\top\F_{rr}^{-1}\F_{r\ell},
\]
where $\mathbf{g}_r$ contains the derivatives of $\Bi$ with respect to the jet-face parameters.

If $\theta_\ell$ is estimated, the covariance bound for the jet-face parameters increases from $\F_{rr}^{-1}$ to the $rr$ block of $\F^{-1}$, denoted by $(\F^{-1})_{rr}$. We compare these alternatives using the spatially averaged mean-square error of the reconstructed profile. Let $\overline{b^2}$ denote the spatial average of $b(\xt)^2$, and let $\overline{v}_{\mathrm{fix}}$ and $\overline{v}_{\mathrm{est}}$ denote the spatially averaged profile-variance bounds when the coefficient is fixed and estimated, respectively. The mean-square error is then
\[
	\underbrace{\delta^2\,\overline{b^2}+\overline{v}_{\mathrm{fix}}}_{\text{coefficient fixed}}
	\qquad\text{or}\qquad
	\underbrace{\overline{v}_{\mathrm{est}}}_{\text{coefficient estimated}} .
\]
Equating the two gives the break-even relative error
\begin{align}
	|\delta^*|=
	\left[
	\frac{\overline{v}_{\mathrm{est}}-\overline{v}_{\mathrm{fix}}}
	{\overline{b^2}}
	\right]^{1/2}.
	\label{eq:breakeven}
\end{align}
The two covariance bounds differ by
\[
	(\F^{-1})_{rr}-\F_{rr}^{-1}
	=\F_{rr}^{-1}\F_{r\ell}\,\F_{\ell r}\F_{rr}^{-1}\,(\F^{-1})_{\ell\ell},
\]
so the numerator is never negative and $|\delta^*|$ equals the relative bound $e_{\mathrm{edge}}$ on $h_{\mathrm{edge}}$ itself (\cref{eq:eh_eedge}). In this local comparison, fixing $h_{\mathrm{edge}}$ is preferable only when its value is known more accurately than it could be estimated from the measurements. Since the variance bounds scale with $\sigma_n^2$, whereas the linearized bias is independent of noise, $|\delta^*|$ scales linearly with $\sigma_n$. We compare these predictions with the results of nonlinear inverse solves.
\subsection{Optimal sensor design}
\label{subsec:design}
This subsection describes how the Fisher information is used to construct sensor layouts and assess their performance. A design criterion maps the Fisher matrix to a scalar measure of estimation precision \citep{fedorov_theory_1972,atkinson_optimum_1992,kay_fundamentals_1993}. We compare four criteria:
\begin{itemize}
	\item D maximizes $\log\det\Frel$, which minimizes the volume of the joint confidence ellipsoid;
	\item A minimizes $\operatorname{tr}\Frel^{-1}$, the sum of the relative variances;
	\item E maximizes $\lmin(\Frel)$, which protects the least-informed direction;
	\item MR minimizes $\max_p(\Frel^{-1})_{pp}$, the largest relative variance of a single parameter.
\end{itemize}
These criteria control different aspects of the uncertainty, so their layouts can differ. MR is most directly related to the precision measure used below. A fifth criterion, K, minimizes the condition number $\kappa(\Frel)$ and is reported for comparison; it measures how evenly the information is spread over the parameter directions, not the precision itself.

With the relative Fisher matrix, the criteria refer to relative parameter errors. This scaling affects the A, E, MR and K layouts, but not the D layouts. For independent noise of equal variance, $\sigma_n$ scales the Fisher matrix without changing the ranking of layouts with the same number of sensors. With nonuniform or correlated noise, the optimal layout can change \citep{yamada_greedy_2022}.

\begin{figure}[tbp]
\centering
\includegraphics{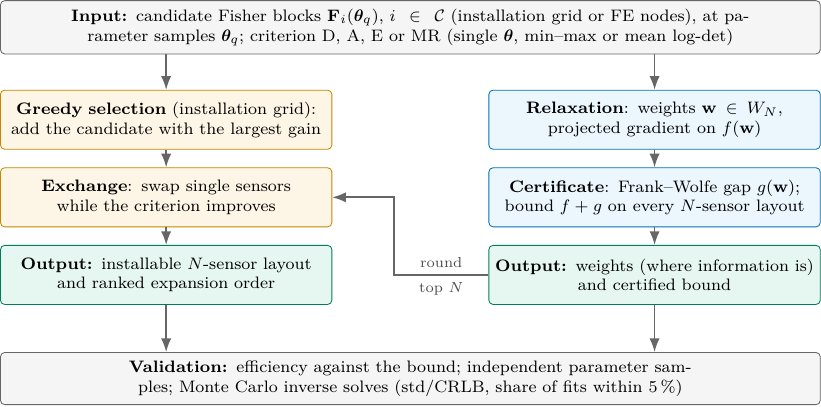}
\caption{Sensor-design workflow. The greedy route selects an installable $N$-sensor layout from the installation grid. The relaxation route assigns weights to the grid or finite-element candidates and provides a certified bound on the performance of every $N$-sensor layout. Rounding and exchange connect the two routes; both are tested by Monte Carlo inverse solves (\cref{subsec:validation}).}
\label{fig:design_workflow}
\end{figure}

\paragraph{Design algorithms.}
The layouts are computed using two methods (\cref{fig:design_workflow}). \emph{Greedy selection} adds one sensor at a time, choosing the candidate that gives the largest improvement in the criterion, until $N$ sensors have been placed. The selection sequence also indicates where additional sensors are most informative. A small ridge, approximately $10^{-9}$ times the mean block trace, keeps the criterion well defined during the first few selections. The regularized D criterion is monotone and submodular, which gives greedy selection a performance guarantee \citep{nemhauser_analysis_1978,shamaiah_greedy_2010}; the other criteria have none. The greedy layouts in \cref{sec:results} are not refined further, except for K, for which they are improved by exchanges.

The second method, \emph{relaxation}, assigns a weight $w_i$ to every candidate \citep{joshi_sensor_2009},
\[
	W_N=\Bigl\{\mathbf{w}:\ 0\le w_i\le1,\ \sum_iw_i=N\Bigr\},
	\qquad
	\F(\mathbf{w})=\sum_iw_i\F_i .
\]
The limit $w_i\le1$ allows at most one sensor per position. Each of the four criteria can be expressed as a concave function $f(\mathbf{w})$ to be maximized. The E and MR criteria are smoothed to obtain differentiable objectives, with known bounds on the smoothing error. The maximum is computed by projected gradient ascent and monitored using the Frank--Wolfe gap \citep{frank_algorithm_1956,jaggi_revisiting_2013}
\begin{align}
	g(\mathbf{w})=\max_{\mathbf{v}\in W_N}\nabla f(\mathbf{w})^\top(\mathbf{v}-\mathbf{w}).
	\label{eq:fw_gap}
\end{align}
Since every $N$-sensor layout is contained in $W_N$, the gap gives an upper bound, $f(\mathbf{w})+g(\mathbf{w})$, on the criterion of any such layout; for E and MR, the smoothing error is added. To obtain a layout, we select the $N$ candidates with the largest weights and then exchange single sensors with unused candidates until no exchange improves the criterion \citep{fedorov_theory_1972}. We call the result a \emph{certified design}: the difference between its criterion and the bound limits how far it can be from the best possible layout, although the exchange itself finds only a local optimum. All D, A, E and MR designs in \cref{sec:results} are obtained in this way unless they are marked as greedy.

\paragraph{Limits and baselines.}
The precision of a layout is measured by the largest relative standard-deviation bound, which for weights $\mathbf{w}$ is
\begin{align}
	r(\mathbf{w})=\max_p\Bigl[\bigl(\Frel(\mathbf{w})^{-1}\bigr)_{pp}\Bigr]^{1/2},
	\qquad
	\Frel(\mathbf{w})=\sum_{i\in\Cand}w_i\,\mathbf{F}_{\mathrm{rel},i}.
	\label{eq:r_w}
\end{align}
For a layout $A$, $w_i=1$ for its sensors and $w_i=0$ otherwise, and its value is denoted by $r_A$. We compare it with two limits. The \emph{all-node limit} is the value obtained with a sensor at every candidate location,
\begin{align}
	r_{\mathrm{all}}=r(\mathbf{1}),
	\label{eq:r_all}
\end{align}
whereas the \emph{lower bound} for $N$ sensors is the minimum over the weights,
\begin{align}
	r_{\mathrm{LB}}(N)=\min_{\mathbf{w}\in W_N}r(\mathbf{w}).
	\label{eq:r_lb}
\end{align}
The weights at this minimum are in general not a realizable layout; the minimum bounds the precision that any $N$-sensor layout can reach. Since adding sensors cannot increase $r$, we have $r_{\mathrm{all}}\le r_{\mathrm{LB}}(N)\le r_A$. The difference between $r_A$ and $r_{\mathrm{LB}}(N)$ is the most that could still be gained by improving the $N$-sensor layout, and the difference between $r_{\mathrm{LB}}(N)$ and $r_{\mathrm{all}}$ is the most that more sensors could improve this bound. Both limits refer to the chosen candidate set.

The minimum in \cref{eq:r_lb} is computed iteratively with a smoothed maximum, $f(\mathbf{w})=-\eta\ln\sum_{p=1}^{P}\exp(v_p/\eta)$, where $v_p=(\Frel(\mathbf{w})^{-1})_{pp}$ and $\eta>0$. This log-sum-exp function is a differentiable approximation of the largest relative variance, with a negative sign. The reported bound accounts for the smoothing and the remaining gap,
\begin{align}
	\underline{r}(N)=\bigl[-\bigl(f(\mathbf{w})+g(\mathbf{w})\bigr)-\eta\ln P\bigr]^{1/2}\le r_{\mathrm{LB}}(N),
	\label{eq:r_lb_num}
\end{align}
and is therefore valid even if the iteration has not fully converged. When a layout must serve $Q$ parameter samples, the maximum also runs over the samples, and $P$ is replaced by $QP$.

For comparison, we also use two simple baselines. The \emph{equally spaced} layouts have their sensors in the first node row below the jet face, either at the midpoints of $N$ equal segments or with one sensor at each plate end. For the \emph{random} layouts, we report the median of 200 layouts drawn from all candidates.

\paragraph{Layouts for the whole parameter range.}
Since $\thb$ is unknown before the experiment, layouts are designed over samples $\{\thb_q\}_{q=1}^Q$ of the parameter box. The \emph{min--max layout} prioritizes worst-case precision across these samples, whereas the \emph{mean-log-det layout} favors average information content and may be less precise at difficult parameter points. The former minimizes the largest relative standard deviation over the samples,
\begin{align}
	\min_{|A|=N}\;\max_{1\le q\le Q}\;r_A(\thb_q),
	\label{eq:minmax}
\end{align}
and the latter maximizes the D criterion averaged over the samples,
\begin{align}
	\Phi(\mathbf{w})=\frac1Q\sum_{q=1}^{Q}\log\det\Frel\bigl(\thb_q;\mathbf{w}\bigr).
	\label{eq:ensemble_D}
\end{align}
Both layouts are obtained as described above, by relaxation over all samples, rounding and exchange.

The samples are the points of each parameter map, including the hidden parameters, or the swept values when a single parameter varies. Samples at which no $N$-sensor layout can reach strong precision at \SI{0.5}{\kelvin} are left out of the design, because they would otherwise determine the min--max layout. These are 2.0--2.5\,\% of the samples when all nodes are candidates (\cref{app:one_layout}). The layouts are thus designed for the part of the range where strong precision is achievable. The samples left out remain in the maps and in all reported coverages, where they count as not strong. An independent set of points is used to check the layouts away from the design samples (\cref{app:one_layout}) \citep{mckay_comparison_1979}.

To find how many sensors are needed, we compute the min--max layout for $N=1$ to 40 and report the smallest $N$ for which a given share of the map is strong. This number is sufficient for the min--max layout, but another layout could need fewer sensors.

To find which parameter decides where the sensors should be, we use the first-order Sobol' index \citep{sobol_global_2001}. For a quantity $Y(\thb)$ of the layout optimized for $\thb$, such as the position of a sensor group, it is
\begin{align}
	\mathcal{S}_p=\frac{\mathrm{Var}_{\theta_p}\bigl(\mathbb{E}[Y\mid\theta_p]\bigr)}{\mathrm{Var}(Y)},
	\label{eq:sobol_index}
\end{align}
where $\mathbb{E}[Y\mid\theta_p]$ is the mean of $Y$ over the other parameters. It is the share of the variation of $Y$ explained by $\theta_p$ alone, over the grid points of the parameter box.

\paragraph{Validation of the linearized predictions.}
\label{subsec:validation}
The designs rely on linearized sensitivities, so we test them in two ways. The first test asks whether the estimates scatter as predicted when the model is correct. Synthetic data are generated on a finer model than the inverse model, to avoid an inverse crime, and independent Gaussian noise with the standard deviation $\sigma_n$ of the design is added. For each configuration, 200 noisy data sets are fitted. The empirical standard deviations are compared with the linearized predictions, and we report the share of fits in which all parameters are recovered within 5\,\%. The second test uses the CFD--CHT data, whose profiles the inverse model cannot represent exactly.

All fits use a trust-region method with exact Jacobians. Every nondimensional parameter may vary between $10^{-4}$ and 5, so the fits are not restricted to the parameter box. The initial guesses are the true values with a random change of 10\,\% standard deviation for synthetic data, and the Gaussian fit to the CFD profile for noisy CFD--CHT data. The tests therefore assess the local accuracy of the estimates, not the convergence from a poor initial guess.

	\section{Numerical setup}
	\label{sec:setup}
	This section specifies the physical configuration, parameter ranges, candidate sensor locations, and computational settings used to instantiate the problem and methodology developed in \cref{sec:problem,sec:identifiability}.
	\subsection{Configuration}
	\label{subsec:configuration}
	
	The configuration follows the CFD--CHT study of \citet{maitra_generalized_2026} and consists of a slot jet impinging on an AISI 304 plate. The geometry, material properties, and operating conditions are summarized in \cref{tab:configuration}. The plate is initially heated and cooled by the jet over a period of \SI{300}{\second}. Each sensor provides 120 temperature readings at intervals of \SI{2.5}{\second}.
	
	Three candidate sensor sets are considered. The set $\Cand_{\mathrm{FE}}$ contains the finite-element nodes away from the jet-cooled face (\cref{subsec:discretization}) and provides a benchmark for the information available from measurements throughout the plate. The installation grid $\Cand_{\mathrm{grid}}\subset\Cand_{\mathrm{FE}}$ consists of 64 physically installable locations corresponding to existing sensor holes, arranged uniformly on an $8\times8$ grid. Designs on this set therefore select a prescribed number of locations from an available installation grid. The surface set $\Cand_{\mathrm{surf}}$ contains locations on the bottom face and side edge, where thermocouples can be mounted without drilling. The bottom face remains insulated beneath these sensors, and interior locations are excluded.
	
	The installation-grid locations are specified by the candidate centers
	\begin{align}
		\xt_{i}=\frac{i_{\mathrm{col}}-\tfrac12}{8},\qquad
		\yt_{j}=\frac{j_{\mathrm{row}}-\tfrac12}{8}\,y_r,\qquad
		i_{\mathrm{col}},j_{\mathrm{row}}\in\{1,\ldots,8\}.
	\end{align}
	The highest row lies closest to the cooled Robin boundary. The grid spacings are \SI{7.5}{\milli\meter} in the $x$ direction and \SI{1.875}{\milli\meter} in the $y$ direction. These locations are nodes of the design mesh and its refinements. The surface set comprises 65 bottom-face nodes and 16 side-edge nodes, giving 80 distinct locations. All three candidate sets are therefore subsets of the corresponding finite-element meshes.
	
	The parameter ranges in \cref{tab:configuration} define a conservative model-based parameter box rather than a calibrated probability distribution for the jet operating conditions. Samples drawn from this box represent only the stated parameter ranges and do not provide a worst-case guarantee outside them. The side-edge coefficient is sampled logarithmically, while the Gaussian jet-face parameters are constrained by the condition $\Bimax>\Bibase$. The resulting ranges encompass profiles with different widths and strengths around the reference configuration discussed below.
	
	\begin{table}[tbp]
		\centering
		\caption{Physical configuration, operating conditions, and parameter ranges.}
		\label{tab:configuration}
		\small
		\begin{tabular}{@{}l>{\raggedright\arraybackslash}p{0.60\textwidth}@{}}
			\toprule
			Plate & $L_x\times L_y=\SI{60}{\milli\meter}\times\SI{15}{\milli\meter}$ (half cross-section), AISI 304 \\
			Properties & $k=\SI{16.27}{\watt\per\meter\per\kelvin}$, $\rho=\SI{7920}{\kilo\gram\per\cubic\meter}$, $c_p=\SI{538}{\joule\per\kilogram\per\kelvin}$ \\
			Jet & slot width $W=\SI{6}{\milli\meter}$, $H/W=4$, $T_\infty=\SI{293}{\kelvin}$, $Re=5000$, \num{10000}, \num{15000} \\
			Initial temperature, record & $T_0=\SI{673}{\kelvin}$; \SI{300}{\second}, readings every \SI{2.5}{\second} (120) \\
			Edge and bottom in the CFD--CHT data & $h_{\mathrm{edge}}=\SI{25}{\watt\per\meter\squared\per\kelvin}$ ($\Biedge=0.092$), adiabatic bottom; wrapped runs: CFD-computed edge cooling (\cref{tab:wrapped}) \\
			$h_{\mathrm{edge}}$ box & $\Biedge\in[0.03,0.3]$ (logarithmic), i.e.\ $h_{\mathrm{edge}}\approx8$--\SI{81}{\watt\per\meter\squared\per\kelvin} \\
			Gaussian box & $\sigma\in[0.125,0.5]$, $\Bimax\in[0.3,1.5]$, $\Bibase\in[0.1,0.7]$, $\Bimax>\Bibase$, i.e.\ $h_{\max}\approx81$--407 and $h_{\mathrm{base}}\approx27$--\SI{190}{\watt\per\meter\squared\per\kelvin} ($k/L_x=\SI{271}{\watt\per\meter\squared\per\kelvin}$) \\
			Reference point $\thb_{\mathrm{ref}}$ & Gaussian fit to the CFD $h(x)$ at $Re=5000$ (\cref{fig:setup_hx}a): $\sigma=0.187$ (\SI{11.2}{\milli\meter}), $\Bimax=0.629$ ($h_{\max}=171$), $\Bibase=0.224$ ($h_{\mathrm{base}}=60.7$), $\Biedge=0.0922$ ($h_{\mathrm{edge}}=25$\,\si{\watt\per\meter\squared\per\kelvin}) \\
			Candidates & FE nodes off the jet face (1040); $8\times8$ installation grid (64); bottom face and edge (80) \\
			Noise & $\sigma_n=0.5$, 1, 2, \SI{5}{\kelvin} per reading \\
			\bottomrule
		\end{tabular}
	\end{table}
	
	\subsection{CFD--CHT data}
	
	The CFD--CHT simulations of \citet{maitra_generalized_2026} provide the data used to assess the sensor designs. The solid temperatures serve as measurements for the inverse problem, while the heat-transfer coefficients computed from the simulations provide reference values for the estimates.
	
	The data are obtained from two-dimensional conjugate heat-transfer simulations performed using OpenFOAM's \texttt{chtMultiRegionFoam} solver with the $k$--$\omega$ SST turbulence model. The jet-face mesh satisfies $y^+<1$, and further details of the simulations with a prescribed side-edge coefficient are given in \citet{maitra_generalized_2026}. In each simulation, the plate cools in a frozen flow field obtained from a steady solution. Solid temperatures are stored at intervals of \SI{0.25}{\second}. The reference jet-face coefficient $h(x)$ is computed from the wall heat flux and the wall-to-jet temperature difference, and is averaged over the cooling record. The instantaneous coefficient varies by at most 3\,\% over the record, so $h(x)$ is treated as constant in time.
	
	Three simulations are considered at $Re=5000$, \num{10000}, and \num{15000}, with a prescribed side-edge coefficient of \SI{25}{\watt\per\meter\squared\per\kelvin} and an adiabatic bottom boundary. In these cases, the side-edge coefficient is known and spatially uniform. They therefore provide reference data for the inverse problem under prescribed edge cooling.
	
	To examine the effect of spatially varying edge cooling, three additional simulations are performed at the same Reynolds numbers using wrapped-side conditions, in which the CFD model computes the edge cooling from the flow around the edge (buoyancy is neglected) rather than imposing a uniform coefficient. These simulations use the same cooling record. The resulting edge cooling is spatially nonuniform: the coefficient is lowest 2--\SI{3}{\milli\meter} above the bottom and highest in the upper part of the edge, towards the jet face (\cref{fig:cfd_hx}b,c for the two higher Reynolds numbers). The time-averaged edge coefficients, weighted by edge length, are \SI{25.8}{\watt\per\meter\squared\per\kelvin}, \SI{43.4}{\watt\per\meter\squared\per\kelvin}, and \SI{60.2}{\watt\per\meter\squared\per\kelvin} for the three Reynolds numbers, respectively. They increase with $Re$. Consequently, the prescribed value of \SI{25}{\watt\per\meter\squared\per\kelvin} is representative only of the $Re=5000$ case.
	
	The effect of the CFD mesh on these simulations is examined in \cref{app:cfd_mesh}. A further refinement at $Re=\num{15000}$ changes $h(x)$ by at most 0.3\,\% and the mean edge coefficient by 1.2\,\%.
	
	Although the edge coefficients vary substantially along the edge, their means lie within the side-edge parameter range used in the inverse model. The local maximum at $Re=\num{15000}$, however, reaches \SI{96}{\watt\per\meter\squared\per\kelvin}, exceeding the upper bound of the parameter box. This does not contradict the chosen range: the inverse model represents the edge cooling using a single constant coefficient, so the parameter box bounds the edge-mean coefficient rather than its local values. The edge mean also changes by only 0.6\,\% over the cooling record, supporting the use of a constant-in-time coefficient in the inverse model.
	
	\begin{table}[htbp]
		\centering
		\caption{Operating conditions and edge-cooling characteristics of the wrapped-side CFD--CHT simulations, in which the CFD computes the edge cooling. The edge coefficient $h_{\mathrm{edge}}$ is averaged over the record (\SIrange{0.25}{300}{\second}); its mean along the edge is weighted by length, and its range excludes the \SI{0.5}{\milli\meter} below the upper corner, where the values depend on the mesh. The energy-balance error is $|\Delta E-\int Q\,\mathrm{d}t|/|\Delta E|$ for the solid.}
		\label{tab:wrapped}
		\begin{tabular}{@{}rcccc@{}}
			\toprule
			$Re$ & $h_{\mathrm{edge}}$ mean & $h_{\mathrm{edge}}$ range along edge & $h$ at stagnation & energy-balance error \\
			& \multicolumn{3}{c}{[\si{\watt\per\meter\squared\per\kelvin}]} & \\
			\midrule
			5000        & 25.8 & 4.6--43   & 168 & $7\times10^{-6}$ \\
			\num{10000} & 43.4 & 8.1--70   & 244 & $1\times10^{-5}$ \\
			\num{15000} & 60.2 & 11.7--96 & 310 & $1.4\times10^{-5}$ \\
			\bottomrule
		\end{tabular}
	\end{table}
	
\begin{figure}[tbp]
\centering
\includegraphics{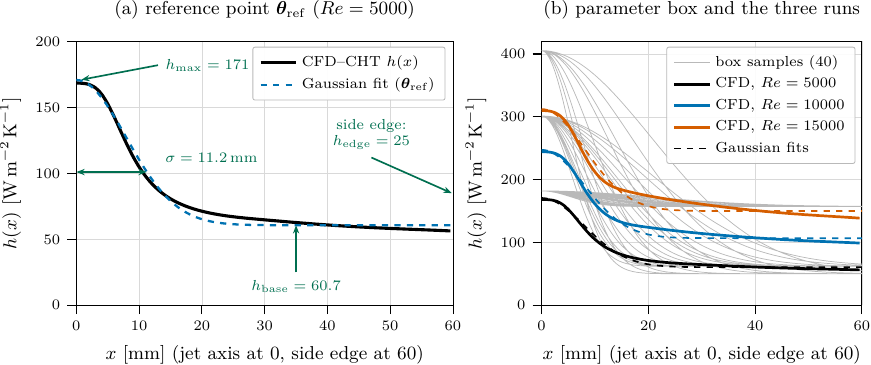}
\caption{Jet-face heat-transfer profiles and Gaussian parameterization. (a) Jet-face heat-transfer coefficient $h(x)$ of the CFD--CHT simulation at $Re=5000$ and its least-squares Gaussian fit, which defines the reference point $\thb_{\mathrm{ref}}$. The peak $h_{\max}$, the width $\sigma$ (the distance at which $h-h_{\mathrm{base}}$ has fallen to $1/e$ of its peak value), and the far-field level $h_{\mathrm{base}}$ are indicated; the side edge has the constant coefficient $h_{\mathrm{edge}}$ [all \si{\watt\per\meter\squared\per\kelvin}, except $\sigma$]. The CFD $h(x)$ is drawn to $x=\SI{59.6}{\milli\meter}$. (b) 40 of the 1600 held-out samples of the Gaussian parameter box (\cref{tab:configuration}), with the CFD--CHT $h(x)$ at the three Reynolds numbers (solid) and their Gaussian fits (dashed).}
\label{fig:setup_hx}
\end{figure}

	\Cref{fig:setup_hx} illustrates the jet-face profiles used as reference data. The three-parameter Gaussian approximates the CFD profiles well: across the six simulations, the best fits differ from them by only 4.0--5.2\,\% in RMS, relative to the mean HTC. The remaining difference occurs mainly beyond the shoulder of the jet profile, where the CFD coefficient decays more gradually while the Gaussian approaches its far-field level.
	
	The reference parameter vector $\thb_{\mathrm{ref}}$ is obtained from the least-squares Gaussian fit to the $Re=5000$ CFD profile. Its corresponding values of $h_{\max}$, $h_{\mathrm{base}}$, and $\sigma$ are reported in \cref{tab:configuration}, together with the prescribed side-edge coefficient. The Gaussian fits to all three Reynolds-number cases lie within the parameter box. The box therefore spans profiles with a range of widths and strengths around the reference profile, as illustrated in \cref{fig:setup_hx}b.
	
	\subsection{Discretization and settings}
	\label{subsec:discretization}
	
	This subsection describes the discretization of the forward and sensitivity problems and the computational settings used for sensor design and inverse reconstruction. For the sensor design, the domain is discretized in FEniCSx \citep{baratta_dolfinx:_2023} using a $64\times16$ mesh of linear $P_1$ Lagrange triangular elements, giving 1105 nodal temperature degrees of freedom. Backward Euler time integration is performed with $\Delta t=\SI{0.25}{\second}$ over \SI{300}{\second}, corresponding to 1200 time steps. The sensitivity equations have the same system matrix as the forward problem (\cref{app:fem_sens}). Because this matrix does not change with time, it is factorized only once for each parameter vector and reused for the temperature and all its sensitivities.
	
	Removing the 65 nodes on the jet-cooled face leaves 1040 finite-element candidate locations. Temperature readings are taken every tenth time step, at
	\[
	t_k=k\cdot\SI{2.5}{\second},\qquad k=1,\ldots,120.
	\]
	The same observation times are used to construct every candidate Fisher matrix and sensitivity map and to evaluate the sensor designs.
	
	The inverse estimates and the synthetic data use finer discretizations than the sensor design. The predicted precision changes very little when the design mesh is refined, whereas discretization error biases the parameter estimates directly (\cref{app:verification}). The inverse model therefore uses a $128\times32$ mesh with $\Delta t=\SI{0.125}{\second}$. The synthetic data are generated on a still finer $512\times128$ mesh with $\Delta t=\SI{0.03125}{\second}$, because using the same mesh for the data and the fit would be an inverse crime and make the validation too optimistic.
	
	The Fisher matrices are evaluated at noise standard deviations $\sigma_n=0.5$, 1, 2, and \SI{5}{\kelvin}. Since $T_0-T_\infty=\SI{380}{\kelvin}$, the corresponding nondimensional noise standard deviation is $\sigma_n/\SI{380}{\kelvin}$. Here, $\sigma_n$ represents the random error of a single reading that remains after calibration; a constant offset of a sensor is not included. The noise variance is common to all candidate locations and observation times. It therefore determines the absolute scale of the Fisher information and the associated uncertainty bounds, but does not affect the ranking of sensor layouts or the selected locations. The noise level is consequently not treated as a design parameter.
	
	In contrast, the realized noise draws used in the Monte Carlo and CFD--CHT reconstruction tests perturb the data supplied to the nonlinear estimator. These realizations can therefore affect the recovered parameters and the resulting profile errors, even though the common noise variance does not change the Fisher-based sensor ranking.
	
	The computations use FEniCSx (DOLFINx~0.10), PETSc~3.25, NumPy~2.4, and SciPy~1.17 in Python. They were performed on a workstation and on CPU nodes of the Madhava computing cluster.

\section{Results and discussion}
\label{sec:results}
The results are organized around the sensor-design process. \Cref{subsec:res_identifiability} assesses the information available from the temperature data when all candidate nodes are used as sensors. \Cref{subsec:res_layouts} develops ten-sensor layouts and evaluates their performance against this all-candidate benchmark. \Cref{subsec:res_bias} then quantifies the estimation bias introduced by prescribing $h_{\mathrm{edge}}$ rather than estimating it jointly with the jet-face coefficients. Finally, \cref{subsec:res_validation} evaluates the linearized predictions through nonlinear inverse solves using noisy synthetic data and CFD--CHT temperatures. Results are reported in terms of $h$ rather than $\Bi$. For the present plate, $h=(k/L_x)\,\Bi$, where $k/L_x=\SI{271}{\watt\per\meter\squared\per\kelvin}$. Consequently, relative sensitivities, relative errors, and precision classifications are identical in the two parameterizations.

\subsection{Identifiability of the jet-face and side-edge coefficients}
\label{subsec:res_identifiability}

To establish a benchmark for the sensor-selection strategy, we first examine the information available when all 1040 candidate FEM nodes are treated as sensors. The resulting sensitivity fields show where the temperature measurements respond to each parameter, while the Fisher information matrix provides local Cram\'er--Rao lower bounds on the estimation uncertainty. This analysis is performed at the reference parameter point and across the prescribed ranges of the unknown parameters (the parameter box), providing a benchmark against which the ten-sensor designs in \cref{subsec:res_layouts} are evaluated.

\paragraph{Where each parameter is seen.}

\begin{figure}[tbp]
\centering
\includegraphics{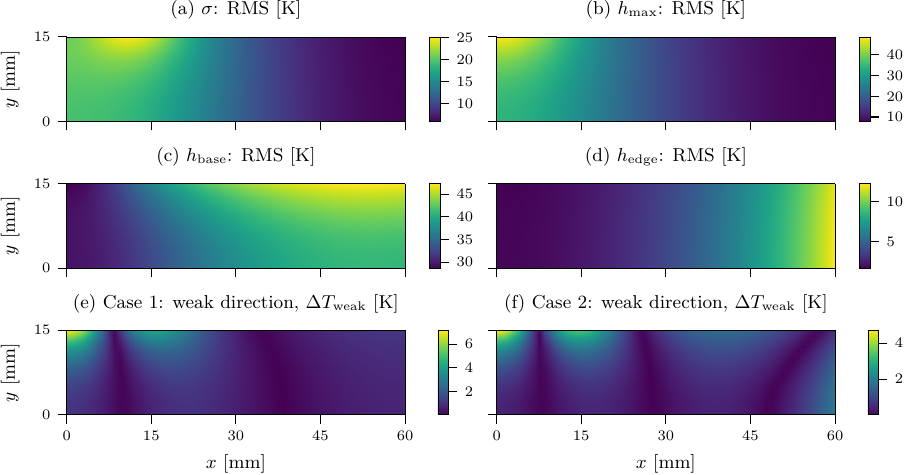}
\caption{Temperature-sensitivity fields at the reference parameters $\thb_{\mathrm{ref}}$, on the modeled half-plate (jet face $y=\SI{15}{\milli\meter}$ on top, jet axis $x=0$, side edge $x=\SI{60}{\milli\meter}$). (a)--(d) Case~2, $\Delta T_p$ (\cref{eq:sens_rms}): RMS over the 120 readings (every \SI{2.5}{\second} to \SI{300}{\second}) of the temperature sensitivity to a relative parameter change, $\theta_p\,\partial T/\partial\theta_p$. (e), (f) $\Delta T_{\mathrm{weak}}$ (\cref{eq:sens_weak}), Cases~1 and~2: temperature sensitivity along the weakest parameter combination of the all-candidate Fisher matrix; each panel uses its own color scale. Values along the jet-face row ($y=\SI{15}{\milli\meter}$) are displayed for completeness, although these nodes are excluded from the candidate sensor set.}
\label{fig:sens_fields}
\end{figure}

At the reference parameter point, we evaluate the finite-element sensitivities at all 1105 mesh nodes over the 120 observation times. The 65 nodes on the jet face are excluded from the candidate set, leaving 1040 candidate locations in the modeled plate. For each candidate, $\Delta T_p$ measures the RMS temperature response to a unit relative perturbation in parameter $\theta_p$, while $c_{pq}$ measures the absolute cosine between the sensitivity histories of two parameters (\cref{eq:sens_rms,eq:sens_cos}). The jet-face sensitivity fields are identical in Cases~1 and~2; \Cref{fig:sens_fields} shows the Case~2 fields, including the side-edge parameter.

The three jet-face parameters have distinct regions of strongest response just below the cooled face, along the first candidate row at $y=\SI{14.06}{\milli\meter}$. The peak coefficient $h_{\max}$ is most visible beneath the jet axis, where its relative sensitivity reaches \SI{46.6}{\kelvin}. The width $\sigma$ is most visible at the jet shoulder, near $x=\SI{10}{\milli\meter}$, with a sensitivity of \SI{24.1}{\kelvin}. The far-field level $h_{\mathrm{base}}$ is strongest near $x=\SI{53}{\milli\meter}$, reaching \SI{46.6}{\kelvin}, and remains at least \SI{28.9}{\kelvin} across the plate because it shifts the cooling level over the entire jet face. By comparison, $h_{\mathrm{edge}}$ produces a more localized and generally weaker response, reaching \SI{12.3}{\kelvin} at the bottom corner of the side edge but only \SI{1.7}{\kelvin} at the jet axis. At the bottom corner, however, its sensitivity exceeds those to $\sigma$ (\SI{6.1}{\kelvin}) and $h_{\max}$ (\SI{8.0}{\kelvin}).

Sensitivity magnitude alone does not determine whether parameters can be separated. At every candidate, the sensitivity histories for $\sigma$ and $h_{\max}$ have $|c_{pq}|>0.99$, with a minimum of 0.992 at the jet axis. Thus, measurements taken at any single candidate location provide little information for distinguishing changes in these two parameters. The corresponding weak direction combines an increase in $\sigma$ with a decrease in $h_{\max}$, producing a wider, flatter jet profile with a similar temperature response. Measurements combining the axis and shoulder regions help distinguish this trade-off. The histories for $h_{\mathrm{base}}$ and $h_{\mathrm{edge}}$ are also strongly aligned, with $c_{pq}$ ranging from 0.956 to nearly 1 across the candidates. A side-edge error can therefore resemble an error in the far-field level at most locations beneath the jet face. Maps of the corresponding sensitivity angles are given in \cref{fig:sens_angles}.

The weak-direction maps in \Cref{fig:sens_fields}e,f show where a sensor responds to the least-informed combination of relative parameter changes. In Case~1, this combination corresponds to a flatter jet profile, with a larger $\sigma$ and a smaller $h_{\max}$. The response is strongest at the jet axis and at the outer shoulder, near $x=\SI{15}{\milli\meter}$. The bottom corner is no better than a typical location: its response is \SI{0.73}{\kelvin}, against a median of \SI{0.75}{\kelvin}. In Case~2, the weak combination additionally involves an increase in $h_{\mathrm{edge}}$, corresponding to stronger edge cooling. The axis and shoulder remain the strongest locations, but the bottom corner now reaches \SI{2.0}{\kelvin}, about four times the median of \SI{0.53}{\kelvin}. This explains why the designs in \cref{subsec:res_layouts} place sensors near the axis and shoulder in both cases, while adding one to four sensors near the bottom corner when $h_{\mathrm{edge}}$ is unknown. In Case~1, where the edge coefficient is prescribed, sensors near the far edge instead provide additional information about $h_{\mathrm{base}}$. The corresponding maps for the D, A, and MR criteria highlight the same regions.

\paragraph{Joint identifiability with every node as a sensor.}

The sensitivity fields show where the information lies; the Fisher information matrix assembled from all candidates quantifies how much is available. \Cref{tab:allnodes_bounds} lists the relative Cram\'er--Rao bounds at $\thb_{\mathrm{ref}}$ for a noise standard deviation of \SI{0.5}{\kelvin}. The largest parameter-wise bound defines the all-node limit, $r_{\mathrm{all}}$ (\cref{eq:r_all}). All relative standard-deviation bounds are below 0.13\,\%, indicating that the complete candidate set contains sufficient local information for highly precise estimation of every parameter, including $h_{\mathrm{edge}}$. In both cases, $\sigma$ has the largest bound, because an overestimated width is compensated by an underestimated peak.

Estimating $h_{\mathrm{edge}}$ increases the largest bound by a factor of only 1.25, but it triples the bound on $h_{\mathrm{base}}$. The sensitivity of $h_{\mathrm{base}}$ is unchanged between the two cases, so this increase arises entirely from the factor $1/\sin\varphi_p$ in \cref{eq:rp_angle}: the temperature responses to $h_{\mathrm{edge}}$ and $h_{\mathrm{base}}$ are closely aligned. The weakest direction remains associated with a flatter jet profile and, in Case~2, also includes increased edge cooling.

\begin{table}[tbp]
	\centering
	\caption{Cram\'er--Rao bounds and parameter correlations with all 1040 candidate nodes as sensors, at $\thb_{\mathrm{ref}}$ and \SI{0.5}{\kelvin} noise: relative standard-deviation bounds $r_p$, correlations $\rho_{pq}$ between the estimation errors (\cref{eq:corr}), and the weakest direction, given as a normalized eigenvector in relative parameter coordinates.}
	\label{tab:allnodes_bounds}
	\small
	\begin{tabular}{@{}lcc@{}}
		\toprule
		& Case~1 ($h_{\mathrm{edge}}$ known) & Case~2 ($h_{\mathrm{edge}}$ estimated) \\
		\midrule
		Bound on jet width $\sigma$ [\%] & 0.102 & 0.128 \\
		Bound on $h_{\max}$ [\%] & 0.056 & 0.063 \\
		Bound on $h_{\mathrm{base}}$ [\%] & 0.009 & 0.027 \\
		Bound on $h_{\mathrm{edge}}$ [\%] & -- & 0.100 \\
		\midrule
		Correlation $\sigma$--$h_{\max}$ & $-0.98$ & $-0.97$ \\
		Correlation $h_{\mathrm{base}}$--$h_{\mathrm{edge}}$ & -- & $-0.94$ \\
		\midrule
		Weakest direction & $(0.88,-0.48,-0.05)$ & $(0.78,-0.35,-0.15,+0.49)$ \\
		in & $(\sigma,h_{\max},h_{\mathrm{base}})$ & $(\sigma,h_{\max},h_{\mathrm{base}},h_{\mathrm{edge}})$ \\
		\bottomrule
	\end{tabular}
\end{table}

\paragraph{Precision limits over the parameter box.}

The reference-point results establish the all-node limit at a single parameter configuration. We next examine how this limit varies over the parameter box, accounting for the dependence of the sensitivities on the unknown parameters. Each map consists of $21\times21$ map points, with each point representing a pair of values of the two parameters on its axes. At each map point, the parameters not represented on the two map axes are varied over prescribed samples, and the worst-case result is retained. In Case~1, the worst case is taken over nine values of $\sigma$. In Case~2, it is taken over 16 Sobol' samples together with the four corners of the hidden-parameter range.

\begin{figure}[tbp]
\centering
\includegraphics{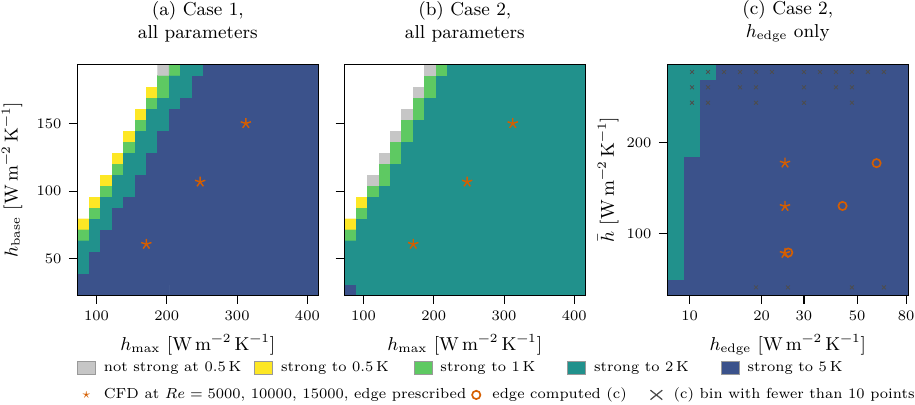}
\caption{Identifiability limit with all candidate nodes as sensors. The color gives the largest of the four noise levels (0.5, 1, 2 and \SI{5}{\kelvin}) at which the error stays below 5\,\%. (a)~Case~1 and (b)~Case~2 use the same criterion and can be compared directly: the relative standard-deviation bounds of \emph{all parameters} must stay below 5\,\%, in the worst case over the parameters not on the axes. White: outside the parameter box ($h_{\max}\leq h_{\mathrm{base}}$). (c)~Case~2 with a different criterion: only the relative error bound of $h_{\mathrm{edge}}$, $e_{\mathrm{edge}}$ (\cref{eq:eh_eedge}), must stay below 5\,\%. All parameter points of the two Case~2 maps are grouped into $15\times15$ bins of $h_{\mathrm{edge}}$ and the mean jet-face coefficient $\bar h$, and the color is that of the largest error in each bin. Markers: the CFD runs at the three Reynolds numbers, placed by the Gaussian fit to their $h(x)$ and, in (c), by their edge coefficient (stars: prescribed; circles: computed).}
\label{fig:allnodes_maps}
\end{figure}

\Cref{fig:allnodes_maps}a shows the resulting map for Case~1 with every candidate node observed, and the all-node columns of \cref{tab:limit} list, for both cases, the share of the $h_{\max}\times h_{\mathrm{base}}$ map that achieves strong precision. For Case~2, the $h_{\max}\times h_{\mathrm{base}}$ map retains strong precision over most of its domain at noise levels up to \SI{2}{\kelvin}. At \SI{5}{\kelvin}, however, only a small fraction of the mapped points satisfy the strong-precision criterion. With $h_{\mathrm{edge}}$ unknown, the noise that can be tolerated at the median point of the map falls from about \SI{16}{\kelvin} to \SI{4}{\kelvin} (\cref{fig:allnodes_maps}a, b), so the joint estimation is clearly harder.

The individual parameters are harder to determine than the profile itself. With all nodes, the errors of the level and the shape of $h(x)$ (\cref{eq:level_shape}) stay below 5\,\% up to more than \SI{15}{\kelvin} at every Case~2 point, whereas the error of $h_{\mathrm{edge}}$ does so only up to about \SI{3.5}{\kelvin}. A poorly determined width does not spoil the shape, because it occurs for nearly flat profiles, where the width hardly changes $h(x)$. The error of $h_{\mathrm{edge}}$ depends on $h_{\mathrm{edge}}$ itself: with all candidates, $e_{\mathrm{edge}}$ stays below $5\,\%$ up to \SI{2}{\kelvin} at every one of the 15176 points of the two Case~2 maps, and at \SI{5}{\kelvin} at 95.2\,\% of them. The criterion is violated only where $h_{\mathrm{edge}}\leq\SI{11}{\watt\per\meter\squared\per\kelvin}$ (\cref{fig:allnodes_maps}c). These limits are specific to the experimental configuration considered here, including the plate geometry, candidate sensor locations, observation schedule, noise model, and assumed Gaussian parameterization; they should not be interpreted as fundamental limits of jet-impingement physics.

The Gaussian fits to the three CFD jet profiles lie within the parameter box. At the map points nearest to these fits, the worst-case tolerable noise over the hidden parameters is 12--\SI{15}{\kelvin} in Case~1 and 3.8--\SI{4.6}{\kelvin} in Case~2, a reduction by about a factor of three. Because the relative standard-deviation bounds scale linearly with the noise standard deviation, these tolerable-noise values can be obtained directly by rescaling the bounds. The maps only show which of the four noise levels they exceed (Case~1: above \SI{5}{\kelvin}, \cref{fig:allnodes_maps}a; Case~2: between \SI{2}{\kelvin} and \SI{5}{\kelvin}, \cref{fig:allnodes_maps}b). The all-candidate analysis therefore shows that the information needed to estimate $h_{\mathrm{edge}}$ is present, but that estimating it jointly with the jet-face parameters reduces the tolerable noise. \Cref{subsec:res_layouts} examines how much of this available information can be retained by ten-sensor layouts.

\subsection{Optimal and robust designs}
\label{subsec:res_layouts}
This section examines optimal sensor layouts for the joint estimation problem. We use ten sensors as a representative, prescribed design budget to compare different layouts; this choice is not intended to represent a fundamental limit on the number of sensors. We first compare designed and equally spaced layouts and examine their optimality and performance relative to the full-candidate limit. We then investigate design robustness over the prescribed parameter ranges and assess the effects of practical sensor-installation constraints.
\subsubsection{Designs at the reference parameters}

\begin{figure}[tbp]
\centering
\includegraphics{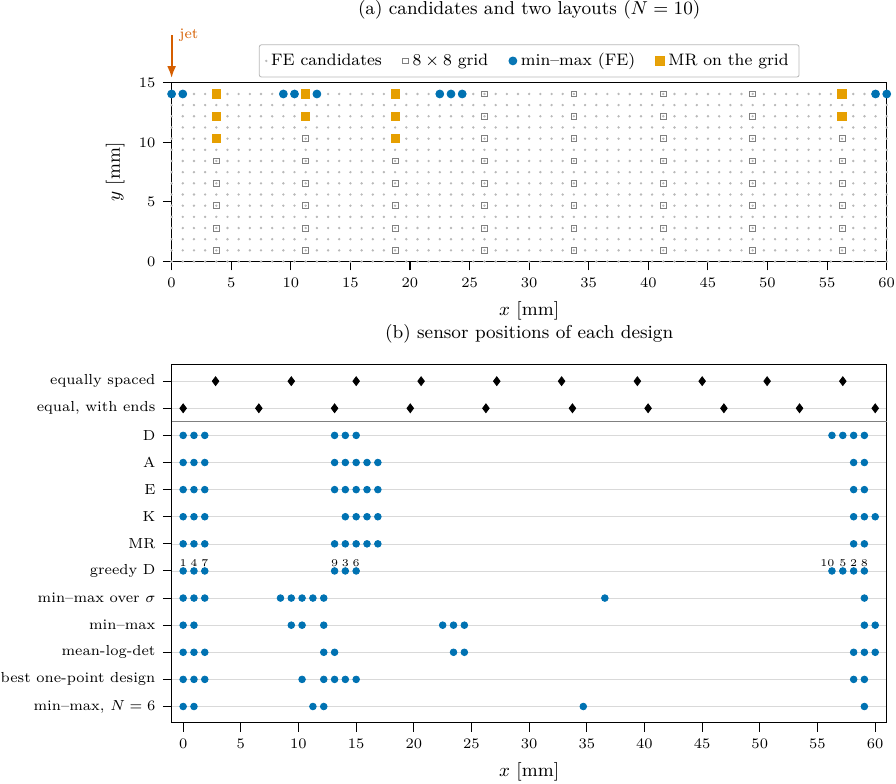}
\caption{Sensor layouts for Case~1 (side-edge coefficient known; $N=10$ unless stated). (a) Plate cross-section (jet face on top, jet axis at $x=0$): FE candidates, $8\times8$ installation grid, min--max layout, MR layout on the grid. (b) Sensor positions of each design along $x$; filled: first node row below the jet face (\SI{0.94}{\milli\meter} deep). Diamonds: the equally spaced baselines, without and with sensors at the two plate ends. The rows from D to greedy D show layouts designed at $\thb_{\mathrm{ref}}$, named by their criterion (\cref{subsec:design}). Best one-point design: of the layouts designed for single parameter points, the one with the highest strong-precision coverage of the map, averaged over the four noise levels. Numbers: order in which greedy D selects the sensors; the other designs have no order.}
\label{fig:c1_layouts}
\end{figure}

\begin{figure}[tbp]
\centering
\includegraphics{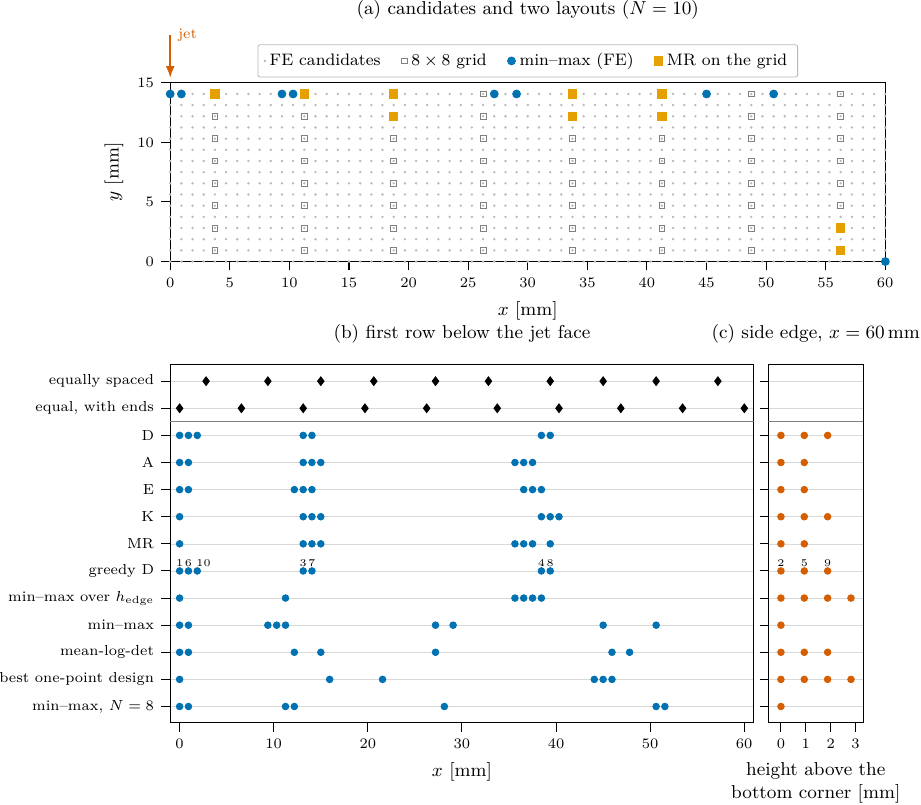}
\caption{Sensor layouts for Case~2 (side-edge coefficient estimated; $N=10$ unless stated). (a) Plate cross-section: FE candidates, $8\times8$ installation grid, min--max layout, MR layout on the grid. (b) Sensors of each layout on the first node row below the jet face, by $x$. Diamonds: the equally spaced baselines, without and with sensors at the two plate ends. The rows from D to greedy D show layouts designed at $\thb_{\mathrm{ref}}$, named by their criterion (\cref{subsec:design}). Best one-point design: of the layouts designed for single parameter points, the one with the highest strong-precision coverage of the map, averaged over the four noise levels. Numbers in (b) and (c): order in which greedy D selects the sensors; the other designs have no order. (c) The remaining sensors of each design, on the side edge ($x=\SI{60}{\milli\meter}$), by height above the bottom corner: all within \SI{2.8}{\milli\meter} of the bottom corner.}
\label{fig:c2_layouts}
\end{figure}

\begin{figure}[tbp]
\centering
\includegraphics{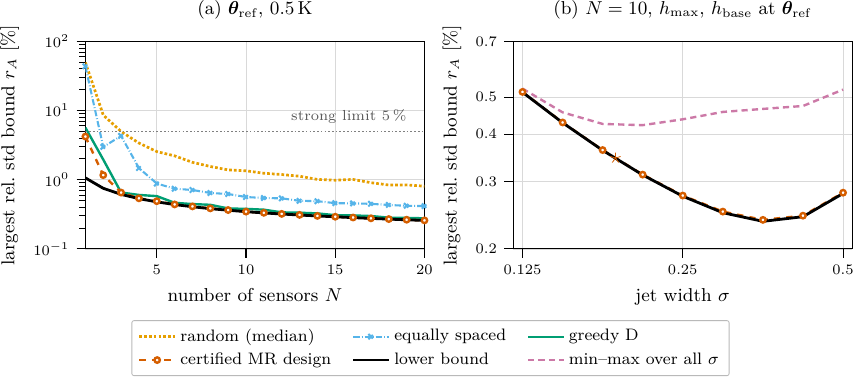}
\caption{Case~1: precision versus sensor count and jet width (\SI{0.5}{\kelvin} noise, FE candidates). The vertical axis shows the largest relative standard-deviation bound among the estimated parameters, $r_A$ (\cref{eq:r_w}); lower values mean higher precision. (a) $r_A$ against $N$ at $\thb_{\mathrm{ref}}$: certified MR design, lower bound valid for every $N$-sensor layout (\cref{eq:r_lb_num}), greedy D, equally spaced sensors, median of random layouts. (b) Sweep of $\sigma$ at $N=10$: layout optimized for each $\sigma$, bound, min--max layout over all $\sigma$; star: $\thb_{\mathrm{ref}}$.}
\label{fig:c1_maxrel}
\end{figure}

\begin{figure}[tbp]
\centering
\includegraphics{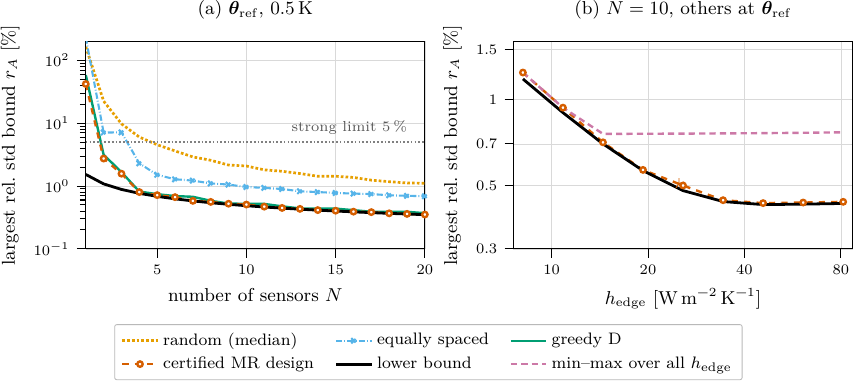}
\caption{Case~2: precision versus sensor count and side-edge coefficient (\SI{0.5}{\kelvin} noise, FE candidates, $h_{\mathrm{edge}}$ estimated). The vertical axis shows the largest relative standard-deviation bound among the estimated parameters, $r_A$ (\cref{eq:r_w}); lower values mean higher precision. (a) $r_A$ against $N$ at $\thb_{\mathrm{ref}}$: certified MR design, lower bound (\cref{eq:r_lb_num}), greedy D, equally spaced sensors, median of random layouts. (b) Sweep of $h_{\mathrm{edge}}$ at $N=10$ (others at $\thb_{\mathrm{ref}}$): layout optimized for each $h_{\mathrm{edge}}$, bound, min--max layout over all $h_{\mathrm{edge}}$; star: $\thb_{\mathrm{ref}}$. $h=(k/L_x)\,\Bi$ with $k/L_x=$ \SI{271}{\watt\per\meter\squared\per\kelvin}.}
\label{fig:c2_maxrel}
\end{figure}

\paragraph{Designed against equally spaced layouts.}
Equally spaced sensors are a common choice and therefore provide a natural baseline (\cref{fig:c1_layouts,fig:c2_layouts}, top rows). With $h_{\mathrm{edge}}$ known, ten equally spaced sensors give a largest relative standard deviation of 0.563\,\% at the reference parameters $\thb_{\mathrm{ref}}$ and \SI{0.5}{\kelvin}, compared with 0.346\,\% for the MR design (\cref{fig:c1_maxrel}a). With $h_{\mathrm{edge}}$ unknown, the corresponding values are 0.965\,\% and 0.508\,\% (\cref{fig:c2_maxrel}a). Thus, equal spacing reduces estimation precision in both cases, although the largest relative standard deviation remains below 5\,\% at the reference parameters. Whether this level of precision is maintained over the full parameter range is examined in \cref{subsec:res_robust}.

\paragraph{Certified optimal designs.}
\label{subsec:res_designs}
Even when $h_{\mathrm{edge}}$ is unknown, the joint estimation problem remains well conditioned at the reference parameters. The ten-sensor MR design reaches a largest relative standard deviation of 0.508\,\%, close to the lower bound of 0.486\,\% that applies to every ten-sensor layout (\cref{eq:r_lb,eq:r_lb_num}). Thus, little further improvement can be expected from changing the layout (\cref{fig:c2_maxrel}). Estimating $h_{\mathrm{edge}}$ increases the largest relative standard deviation by a factor of 1.5: the corresponding MR design reaches 0.346\,\% when $h_{\mathrm{edge}}$ is known. The choice of design criterion has a smaller effect: in Case~2, all five designs lie within 5\,\% of the MR design (\cref{tab:criteria}). The selection method, however, can matter. Greedy selection achieves performance comparable to the certified D- and A-optimal designs, but in Case~2 it performs less well for MR (0.639\,\% compared with 0.508\,\%) and especially for E (1.32\,\% compared with 0.531\,\%). The optimality conditions of the relaxed D-optimal design are verified in \cref{app:design_checks}.

The layouts reveal where the information is concentrated (\cref{fig:c1_layouts,fig:c2_layouts}). With $h_{\mathrm{edge}}$ known, every design places its ten sensors along the first row below the jet face, in three groups: near the jet axis, at the shoulder of the profile, and near the far edge. The weakly identifiable direction is then dominated by the trade-off between $\sigma$ and $h_{\max}$: a wider jet with a lower peak produces a similar temperature response. When $h_{\mathrm{edge}}$ is unknown, the groups near the axis and shoulder remain, but the far-field group moves inward to 35--\SI{40}{\milli\meter}, while 2--3 sensors are placed along the side edge near the bottom corner. These additional sensors help resolve the new weak direction, which also involves $h_{\mathrm{edge}}$. In particular, stronger edge cooling can be partly compensated by a lower far-field level $h_{\mathrm{base}}$; the two effects are most readily distinguished near the bottom corner (\cref{fig:sens_fields}f). Greedy D selection first places one sensor per unknown parameter, each in a different region of the plate, and then adds sensors next to them (\cref{fig:c1_layouts,fig:c2_layouts}). The relaxed designs assign nonzero weights to only 11--12 of the 1040 candidates, leaving relatively little ambiguity in the subsequent rounding step.

The jet-face sensors lie in the first row because $h(x)$ acts directly at the cooled surface, while heat diffusion blurs its effect deeper in the plate. The positions given here apply to this geometry and profile family and should not be transferred unchanged to another plate, material, slot width or observation time.

\begin{table}[tbp]
\centering
\caption{Largest relative standard-deviation bound (\%) of the ten-sensor designs at $\thb_{\mathrm{ref}}$ and \SI{0.5}{\kelvin} noise, by design criterion, for the certified design and greedy selection. The lower bound (\cref{eq:r_lb_num}) holds for every ten-sensor layout. The K design is not certified: it is obtained by greedy selection and exchange.}
\label{tab:criteria}
\begin{tabular}{@{}lcccc@{}}
\toprule
 & \multicolumn{2}{c}{Case~1 ($h_{\mathrm{edge}}$ known)} & \multicolumn{2}{c}{Case~2 ($h_{\mathrm{edge}}$ estimated)} \\
\cmidrule(lr){2-3}\cmidrule(lr){4-5}
Criterion & certified & greedy & certified & greedy \\
\midrule
D & 0.379 & 0.379 & 0.522 & 0.522 \\
A & 0.346 & 0.348 & 0.529 & 0.531 \\
E & 0.346 & 0.393 & 0.531 & 1.32 \\
K & 0.354 & -- & 0.509 & -- \\
MR & 0.346 & 0.359 & 0.508 & 0.639 \\
\midrule
Lower bound & \multicolumn{2}{c}{0.345} & \multicolumn{2}{c}{0.486} \\
\bottomrule
\end{tabular}
\end{table}

\subsubsection{Comparison of ten-sensor layouts with the all-node limit}
\label{subsec:res_joint}

The designs above are optimized for a single set of parameters. We now vary the parameters over their full prescribed ranges and optimize a separate ten-sensor layout for each map point, which minimizes the worst-case $r_A$ (\cref{eq:r_w}) over the hidden parameters. These layouts serve as a benchmark, because choosing them requires knowing the two parameters on the map axes. Comparing these layouts with the all-node limit (\cref{eq:r_all}) separates two possible causes of poor estimation: an insufficient number of sensors or insufficient information in the experiment itself.

\begin{figure}[tbp]
\centering
\includegraphics{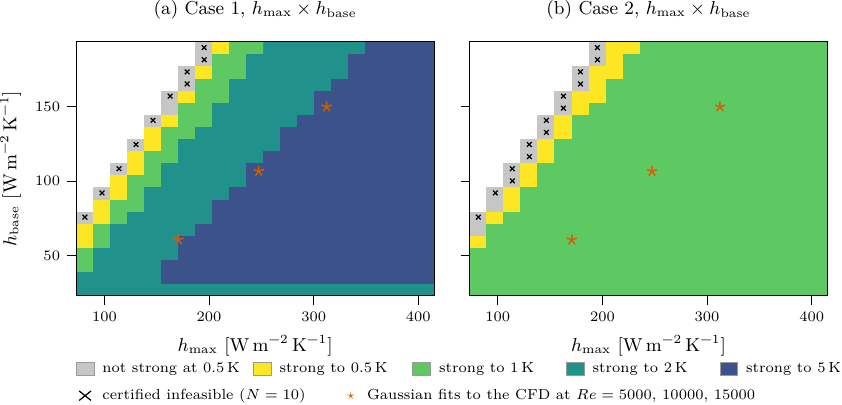}
\caption{Identifiability maps for ten-sensor layouts. Each map point uses its own layout, optimized for the worst case over the parameters not on the axes. The color gives the largest of the four noise levels (0.5, 1, 2 and \SI{5}{\kelvin}) at which the relative standard-deviation bounds of \emph{all parameters} stay below 5\,\% in this worst case. (a)~Case~1, worst case over $\sigma$. (b)~Case~2, worst case over $\sigma$ and $h_{\mathrm{edge}}$. The percentage of the map with strong precision at a given noise level (\cref{tab:limit}) is the area of that color and of all colors for higher noise. White: outside the parameter box ($h_{\max}\le h_{\mathrm{base}}$). Crosses: no ten-sensor layout can meet the limit at \SI{0.5}{\kelvin} (certified). Stars: Gaussian fits to the CFD $h(x)$ at the three Reynolds numbers.}
\label{fig:limit_maps}
\end{figure}

Each color in \cref{fig:limit_maps} represents the largest noise level at which a map point meets the strong-precision criterion. Thus, the fraction of the map classified as strong at \SI{2}{\kelvin} includes the points that remain strong up to \SI{2}{\kelvin} and those that remain strong up to \SI{5}{\kelvin}. With $h_{\mathrm{edge}}$ known, ten sensors are sufficient over 85.7\,\% of the map at \SI{2}{\kelvin}. With $h_{\mathrm{edge}}$ unknown, they are sufficient over 90.9\,\% of the map at \SI{1}{\kelvin}, but at no point at \SI{2}{\kelvin}. Nevertheless, the estimates remain informative: over the same 90.9\,\% of the map, the largest worst-case relative standard deviation lies between 5 and 10\,\%. In Case~2, the all-node limit shows that all candidates together achieve strong precision over 94.3\,\% of the map at \SI{2}{\kelvin}. Thus, over this part of the parameter domain, the limitation arises from the ten-sensor budget rather than from insufficient information in the experiment. At \SI{5}{\kelvin}, even all candidates together achieve strong precision almost nowhere on the Case~2 map, indicating that the limitation then lies in the information available in the experiment (\cref{tab:limit}).

\begin{figure}[tbp]
\centering
\includegraphics{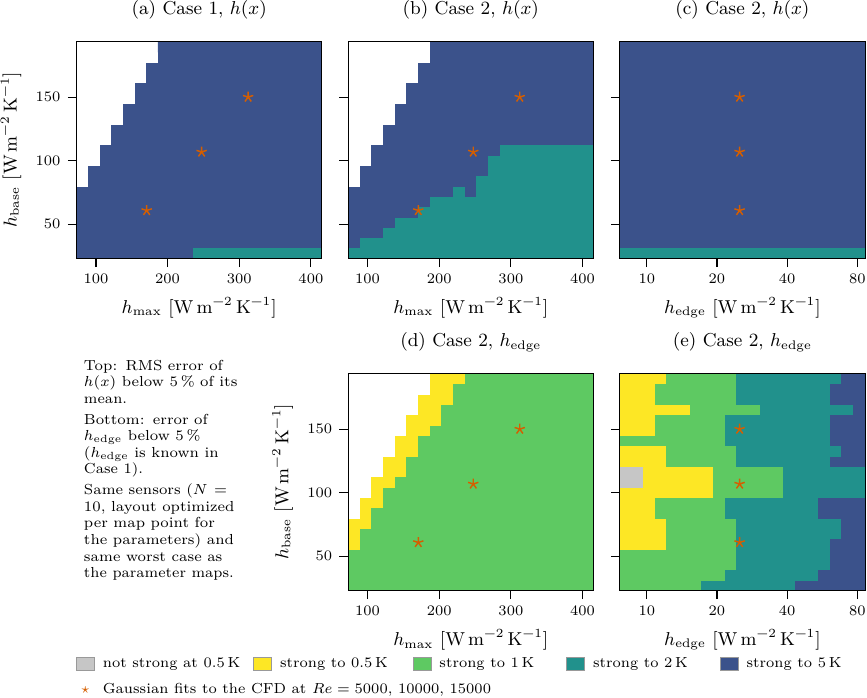}
\caption{Identifiability maps for the quantities of interest. The layouts of \cref{fig:limit_maps} are assessed by the errors of the jet-face profile and the side-edge coefficient instead of those of the individual parameters. The colors have the same meaning as in \cref{fig:limit_maps}, again for an error below 5\,\% in the worst case over the parameters not on the axes. Top row: RMS error of $h(x)$ over the jet face, relative to its mean. Bottom row: relative error of $h_{\mathrm{edge}}$. (a)~Case~1. (b), (d)~Case~2 over $h_{\max}$ and $h_{\mathrm{base}}$. (c), (e)~Case~2 over $h_{\mathrm{edge}}$ and $h_{\mathrm{base}}$; the horizontal stripes in (e) come from the sampling of the other parameters. All errors are Cram\'er--Rao bounds.}
\label{fig:limit_maps_hx}
\end{figure}

The quantities of interest, however, are $h(x)$ and $h_{\mathrm{edge}}$, rather than the individual parameters. When performance is assessed in terms of these quantities (\cref{fig:limit_maps_hx}), the jet-face profile is not the limiting factor: the error in $h(x)$ remains below 5\,\% up to \SI{2}{\kelvin} over the entire map in both cases, even for nearly flat profiles, for which $\sigma$ is poorly determined. The limitation in Case~2 therefore arises from the estimation of $h_{\mathrm{edge}}$.

\begin{figure}[tbp]
\centering
\includegraphics{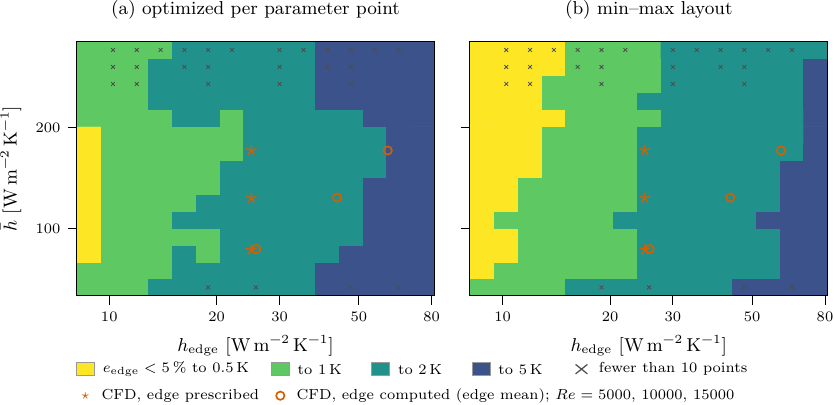}
\caption{Identifiability of the side-edge coefficient with ten sensors (Case~2). The color gives the largest of the four noise levels (0.5, 1, 2 and \SI{5}{\kelvin}) at which the relative error bound of $h_{\mathrm{edge}}$, $e_{\mathrm{edge}}$ (\cref{eq:eh_eedge}), stays below 5\,\%. All parameter points of the two Case~2 maps are grouped by $h_{\mathrm{edge}}$ and the mean jet-face coefficient $\bar h$, and the color is that of the largest error in each bin. (a)~Layout optimized for each parameter point. (b)~Min--max layout of each map. Markers: the CFD runs at the three Reynolds numbers, placed by their edge coefficient and the mean of their Gaussian fit (stars: prescribed edge coefficient; circles: computed).}
\label{fig:edge_level_map}
\end{figure}

For $h_{\mathrm{edge}}$, the parameter-domain map gives a pessimistic picture because the worst-case error at each point includes small values of $h_{\mathrm{edge}}$, which are the most difficult to estimate. \Cref{fig:edge_level_map} therefore shows the error directly as a function of $h_{\mathrm{edge}}$ and the mean jet-face coefficient $\bar h$. The error depends primarily on $h_{\mathrm{edge}}$, with relatively little dependence on $\bar h$. With a layout optimized for each parameter point, the error remains below 5\,\% up to \SI{2}{\kelvin} when $h_{\mathrm{edge}}$ exceeds \SI{24}{\watt\per\meter\squared\per\kelvin}. When $h_{\mathrm{edge}}$ is close to \SI{10}{\watt\per\meter\squared\per\kelvin}, however, this accuracy is achieved only up to 0.5--\SI{1}{\kelvin}. Across all parameter points, 86.3\,\% meet the 5\,\% error criterion at \SI{2}{\kelvin} with a layout optimized for each parameter point, compared with 63.7\,\% with the min--max layout (\cref{tab:edge_share}). The jet width also matters: a wider jet cools the plate near the side edge as well (\cref{app:edge_factors}). At all six CFD operating points, for which $h_{\mathrm{edge}}\ge\SI{25}{\watt\per\meter\squared\per\kelvin}$, even the min--max layout keeps the error below 5\,\% up to \SI{2}{\kelvin}.

\begin{table}[tbp]
\centering
\caption{Coverage of the $h_{\max}\times h_{\mathrm{base}}$ map: percentage of the map with strong precision (largest relative standard-deviation bound below 5\,\%), in the worst case over the hidden parameters, for ten-sensor layouts optimized for each map point and for all candidate nodes as sensors.}
\label{tab:limit}
\small
\begin{tabular}{@{}lcccc@{}}
\toprule
 & \multicolumn{2}{c}{Case~1 ($h_{\mathrm{edge}}$ known)} & \multicolumn{2}{c}{Case~2 ($h_{\mathrm{edge}}$ estimated)} \\
\cmidrule(lr){2-3}\cmidrule(lr){4-5}
Noise & 10 sensors & all nodes & 10 sensors & all nodes \\
\midrule
\SI{0.5}{\kelvin} & 97.1 & 99.7 & 95.8 & 98.4 \\
\SI{1}{\kelvin}   & 93.5 & 97.9 & 90.9 & 97.9 \\
\SI{2}{\kelvin}   & 85.7 & 95.3 & 0 & 94.3 \\
\SI{5}{\kelvin}   & 53.5 & 86.5 & 0 & 0.26 \\
\bottomrule
\end{tabular}
\end{table}

\begin{table}[tbp]
\centering
\caption{Coverage for the side-edge coefficient in Case~2: percentage of all 15176 parameter points of the two maps at which the relative error bound of $h_{\mathrm{edge}}$, $e_{\mathrm{edge}}$ (\cref{eq:eh_eedge}), is below 5\,\%. Each parameter point counts once, without a worst case over the hidden parameters.}
\label{tab:edge_share}
\begin{tabular}{@{}lccc@{}}
\toprule
Sensors & \SI{1}{\kelvin} & \SI{2}{\kelvin} & \SI{5}{\kelvin} \\
\midrule
Ten-sensor layout optimized for each parameter point & 99.7 & 86.3 & 42.8 \\
Min--max ten-sensor layout of each map & 91.7 & 63.7 & 27.5 \\
All candidate nodes & 100 & 100 & 95.2 \\
\bottomrule
\end{tabular}
\end{table}

\subsubsection{One layout for the whole parameter range}
\label{subsec:res_robust}

The true parameters are not known before the experiment, so a single sensor layout must perform well over the entire parameter range. We first examine variations in individual parameters, then consider simultaneous variation of all parameters, and finally determine how many sensors are required.

In Case~1, we vary the true jet width $\sigma$, with the other parameters at their reference values. At \SI{0.5}{\kelvin}, a single layout for the full range of $\sigma$ increases the worst-case largest relative standard deviation by a factor of only 1.02 compared with the individually optimized layouts, and by up to 1.95 elsewhere (\cref{fig:c1_maxrel}b). The min--max layout minimizes only the largest value over the range, which is set by the narrowest jet, so it does not use the higher precision that is possible at larger $\sigma$. We focus on $\sigma$ because it largely determines where the shoulder sensors should be placed: it alone accounts for more than 99\,\% of the variation in their position (\cref{eq:sobol_index}), which shifts from 10 to \SI{30}{\milli\meter} over the range considered (\cref{app:one_layout}). In Case~2, we vary $h_{\mathrm{edge}}$ in the same way. A single layout then achieves the same worst-case value as the individually optimized layouts, 1.25\,\%, and is up to 1.76 times less precise elsewhere (\cref{fig:c2_maxrel}b). In both cases, the largest relative standard deviation remains well below 5\,\%.

When all parameters are allowed to vary, we compare two layouts for the whole range: the min--max layout (\cref{eq:minmax}), which protects against the worst-case parameter combination, and the mean-log-det layout (\cref{eq:ensemble_D}), which favors average performance. In Case~1, their performance is similar (\cref{tab:c1_layouts}). In Case~2, the better choice depends on the noise level (\cref{tab:c2_layouts}). At \SI{0.5}{\kelvin}, both layouts achieve strong precision over approximately 95\,\% of the $h_{\max}\times h_{\mathrm{base}}$ map. At \SI{1}{\kelvin}, the mean-log-det layout remains strong over 64.7\,\% of the map, whereas the min--max layout is strong nowhere. Thus, in terms of strong-precision coverage on this map, the mean-log-det layout performs better at the higher noise level.

\begin{table}[!htb]
\centering
\caption{Coverage of the Case~1 parameter map for different ten-sensor layouts: percentage of the 385 map points with strong precision (largest relative standard-deviation bound below 5\,\%), in the worst case over $\sigma$.}
\label{tab:c1_layouts}
\begin{tabular}{@{}lcccc@{}}
\toprule
Layout & \SI{0.5}{\kelvin} & \SI{1}{\kelvin} & \SI{2}{\kelvin} & \SI{5}{\kelvin} \\
\midrule
Layout optimized for each map point & 97.1 & 93.5 & 85.7 & 53.5 \\
Min--max layout & 96.1 & 92.2 & 82.6 & 40.5 \\
Mean-log-det layout & 95.8 & 91.2 & 80.5 & 35.1 \\
MR layout for $\thb_{\mathrm{ref}}$ & 95.8 & 91.7 & 81.6 & 31.7 \\
Equally spaced (baseline) & 94 & 87 & 71.2 & 13 \\
Equally spaced with both ends & 94.8 & 88.8 & 74.5 & 19.5 \\
\bottomrule
\end{tabular}
\end{table}

\begin{table}[!htb]
\centering
\caption{Coverage of the Case~2 parameter maps for different ten-sensor layouts: percentage of the map points with strong precision (largest relative standard-deviation bound below 5\,\%). Top: $h_{\max}\times h_{\mathrm{base}}$ map (385 points, worst case over $\sigma$ and $h_{\mathrm{edge}}$). Bottom: $h_{\mathrm{edge}}\times h_{\mathrm{base}}$ map (441 points, worst case over $\sigma$ and $h_{\max}$).}
\label{tab:c2_layouts}
\begin{tabular}{@{}lcccc@{}}
\toprule
Layout & \SI{0.5}{\kelvin} & \SI{1}{\kelvin} & \SI{2}{\kelvin} & \SI{5}{\kelvin} \\
\midrule
\multicolumn{5}{@{}l}{$h_{\max}\times h_{\mathrm{base}}$} \\
Layout optimized for each map point & 95.8 & 90.9 & 0 & 0 \\
Min--max layout & 95.8 & 0 & 0 & 0 \\
Mean-log-det layout & 94.5 & 64.7 & 0 & 0 \\
MR layout for $\thb_{\mathrm{ref}}$ & 91.7 & 0 & 0 & 0 \\
Equally spaced (baseline) & 0 & 0 & 0 & 0 \\
Equally spaced with both ends & 0 & 0 & 0 & 0 \\
\midrule
\multicolumn{5}{@{}l}{$h_{\mathrm{edge}}\times h_{\mathrm{base}}$} \\
Layout optimized for each map point & 61.2 & 23.8 & 0 & 0 \\
Min--max layout & 51.7 & 15.9 & 0 & 0 \\
Mean-log-det layout & 52.4 & 14.3 & 0 & 0 \\
MR layout for $\thb_{\mathrm{ref}}$ & 33.1 & 0 & 0 & 0 \\
Equally spaced (baseline) & 22.4 & 2.49 & 0 & 0 \\
Equally spaced with both ends & 39.7 & 2.95 & 0 & 0 \\
\bottomrule
\end{tabular}
\end{table}

With $h_{\mathrm{edge}}$ unknown, equally spaced sensors do not provide reliable precision over the parameter range (\cref{tab:c2_layouts}). On the $h_{\max}\times h_{\mathrm{base}}$ map, no point achieves strong precision at \SI{0.5}{\kelvin} with equally spaced sensors, whereas the min--max layout achieves strong precision over 95.8\,\% of the map. On the $h_{\mathrm{edge}}\times h_{\mathrm{base}}$ map, equally spaced sensors achieve strong precision over 22.4\,\% of the map, compared with 51.7\,\% for the min--max layout. Including sensors at both plate ends increases this coverage to 39.7\,\%. However, even this modified layout achieves no strong-precision points on the $h_{\max}\times h_{\mathrm{base}}$ map. On this map, the reason is that equally spaced layouts do not place a sensor near the bottom corner of the side edge, where the effects of $h_{\mathrm{edge}}$ and $h_{\mathrm{base}}$ are most readily distinguished: moving the sensor nearest the edge to this corner raises the coverage from 0 to 93.5\,\%. When $h_{\mathrm{edge}}$ is known, this additional measurement is unnecessary: equally spaced layouts then remain close to the optimized designs at \SI{0.5}{\kelvin}, with the performance gap becoming more pronounced only at higher noise levels (\cref{tab:c1_layouts}).

\begin{figure}[tbp]
\centering
\includegraphics{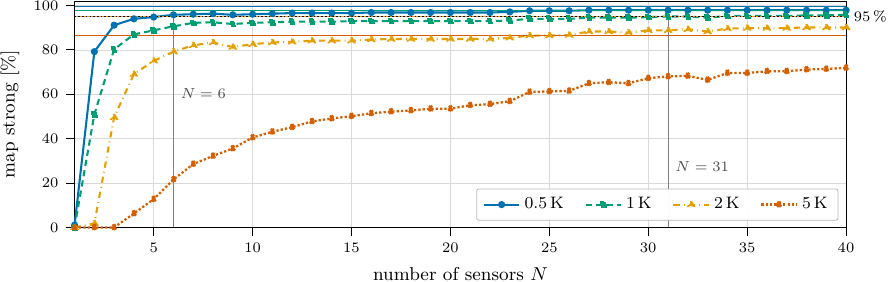}
\caption{Strong-precision coverage against sensor count for Case~1: percentage of the identifiability map with strong precision (largest relative standard-deviation bound below 5\,\%) for the min--max layout with $N$ sensors, at four noise levels. Thin lines: all 1040 candidate nodes, the limit for any $N$.}
\label{fig:c1_count}
\end{figure}

\begin{figure}[tbp]
\centering
\includegraphics{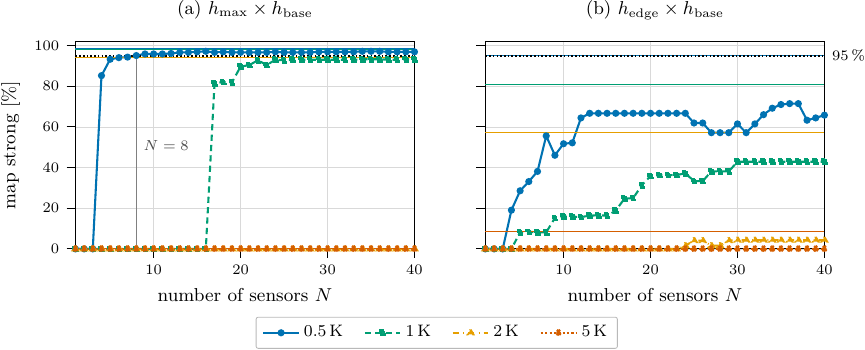}
\caption{Strong-precision coverage against sensor count for Case~2, as in \cref{fig:c1_count}, for the min--max layout with $N$ sensors at four noise levels. Thin lines: all 1040 candidate nodes. (a) $h_{\max}\times h_{\mathrm{base}}$ map; (b) $h_{\mathrm{edge}}\times h_{\mathrm{base}}$ map. The layout for each $N$ is designed on its own feasible set, so the coverage need not grow with $N$.}
\label{fig:c2_count}
\end{figure}

Finally, we determine how many sensors the min--max layout requires to achieve strong precision over 95\,\% of the $h_{\max}\times h_{\mathrm{base}}$ map (\cref{fig:c1_count,fig:c2_count}). At \SI{0.5}{\kelvin}, 6 sensors are sufficient in Case~1 and 8 in Case~2. At \SI{1}{\kelvin}, the min--max layout needs 31 sensors in Case~1, whereas Case~2 does not reach 95\,\% coverage even with 40 sensors. At \SI{2}{\kelvin}, even the complete set of 1040 candidate nodes falls just short of the target in Case~2, achieving 94.3\,\% coverage; at \SI{5}{\kelvin}, strong precision is achieved over almost none of the map. The $h_{\mathrm{edge}}\times h_{\mathrm{base}}$ map is more demanding: with up to 40 sensors, its strong-precision coverage remains below 72\,\% even at \SI{0.5}{\kelvin}. Increasing the sensor count beyond the minimum required can nevertheless improve precision and provide redundancy against individual sensor failures.

\subsubsection{Practical constraints}
\label{subsec:res_candsets}

In practice, sensors cannot be placed at every finite-element node. We therefore repeat the design using two restricted candidate sets: an $8\times8$ installation grid and the bottom face and side edge, where thermocouples can be attached without drilling (\cref{tab:candsets}).

On the installation grid, the largest relative standard deviation at the reference parameters increases by factors of 1.5 in Case~1 and 1.4 in Case~2 compared with the unrestricted designs. In Case~1, the strong-precision coverage at \SI{0.5}{\kelvin} remains close to that of the unrestricted designs. In Case~2, this is also true when the layout is optimized separately at each map point, but not for the min--max layout, whose coverage drops from 95.8 to 59\,\%. The mean-log-det layout still achieves 91.9\,\% coverage and is therefore the better single layout on the grid. At \SI{1}{\kelvin}, none of the ten-sensor layouts designed on the grid achieves strong precision anywhere on the Case~2 map. The main limitation is geometric: the grid stops \SI{3.75}{\milli\meter} short of the side edge, preventing sensors from being placed near the bottom corner, where the effects of $h_{\mathrm{edge}}$ and $h_{\mathrm{base}}$ are most readily distinguished.

The surface-mounted candidate set includes this region, but most of its nodes lie on the bottom face, far from the jet. Consequently, the largest relative standard deviation is higher than for the unrestricted designs by a factor of 3.6 in Case~1 and 3.9 in Case~2. Moreover, in Case~2, approximately one-third of the parameter map cannot achieve strong precision at \SI{0.5}{\kelvin} with any ten-sensor surface layout. Surface-mounted thermocouples are therefore viable mainly at low noise levels and over a restricted part of the parameter range. Tests of the grid and surface layouts using noisy measurements and CFD--CHT data are presented in \cref{app:grid_surface}.

\begin{table}[htbp]
\centering
\caption{Effect of the candidate set on sensor-design performance, for ten-sensor layouts at \SI{0.5}{\kelvin} noise. $n$: number of candidates. Largest bound: largest relative standard-deviation bound of the MR design at $\thb_{\mathrm{ref}}$. Coverage: percentage of the $h_{\max}\times h_{\mathrm{base}}$ map with strong precision, for the layout optimized for each map point / the min--max layout. $N_{95}$: smallest number of sensors with which the min--max layout reaches 95\,\% coverage. CFD RMS: RMS error of $h(x)$ on the CFD--CHT data at $Re=5000$, for the selected layout of each candidate set (\cref{subsec:res_cfd}).}
\label{tab:candsets}
\small\setlength{\tabcolsep}{4pt}
\begin{tabular}{@{}llccccc@{}}
\toprule
Case & Candidates & $n$ & largest bound [\%] & coverage [\%] & $N_{95}$ & CFD RMS [\%] \\
\midrule
1 & FE nodes & 1040 & 0.346 & 97.1 / 96.1 & 6 & 4.78 \\
  & grid & 64 & 0.517 & 94.3 / 94 & 30 & 5.66 \\
  & surfaces & 80 & 1.24 & 77.4 / 75.1 & $>$40 & 7.99 \\
\midrule
2 & FE nodes & 1040 & 0.508 & 95.8 / 95.8 & 8 & 4.43 \\
  & grid & 64 & 0.689 & 93 / 59 & $>$40 & 4.7 \\
  & surfaces & 80 & 1.97 & 64.4 / 60 & $>$40 & 6.07 \\
\bottomrule
\end{tabular}
\end{table}

The available sensor positions also influence the choice of design method (\cref{tab:practical_roles}) \citep{ucinski_optimal_2004,alexanderian_optimal_2021}. For a fixed set of candidate positions, as in our earlier jet-cooling study \citep{hazra_pinnbased_2026}, greedy selection followed by exchange produces a layout that can be implemented directly. The selection sequence also indicates where additional sensors would be most beneficial \citep{shamaiah_greedy_2010,saito_determinantbased_2021,manohar_datadriven_2018}. When sensor positions are unrestricted, the relaxed design identifies regions of high information content and provides a lower bound on the achievable uncertainty, but its weights must still be converted into a discrete sensor layout \citep{kiefer_equivalence_1960,atkinson_optimum_1992}. The two approaches can also be combined: the relaxed design can guide the construction of an installation grid, after which greedy selection identifies the sensor locations on that grid. If measurement errors are correlated or vary with sensor position, the corresponding noise covariance should be incorporated into both design steps \citep{yamada_greedy_2022}.

\begin{table}[tbp]
\centering
\caption{Sensor-design strategies for different measurement-system constraints.}
\label{tab:practical_roles}
\small
\begin{tabular}{>{\raggedright\arraybackslash}p{0.18\textwidth}>{\raggedright\arraybackslash}p{0.28\textwidth}>{\raggedright\arraybackslash}p{0.2\textwidth}>{\raggedright\arraybackslash}p{0.22\textwidth}}
\toprule
Measurement constraint & Examples & Design strategy & Design output\\
\midrule
Fixed installation grid & Thermocouples or RTDs in drilled holes; fixed channel count, wiring and access limits & Greedy selection with exchange & Installable $N$-sensor layout, ranked expansion order\\
Free positions & Thermocouples drilled anywhere (new rig), movable probes & Relaxation over all finite-element nodes, rounding and exchange & Weights (where information is), certified bound\\
Surfaces only & Thermocouples attached to the bottom face or edge (no drilling) & Relaxation over the surface nodes & Which face and region to instrument, certified bound\\
\bottomrule
\end{tabular}
\end{table}

\subsection{Cost of assuming the side-edge coefficient}
\label{subsec:res_bias}

\begin{figure}[tbp]
\centering
\includegraphics{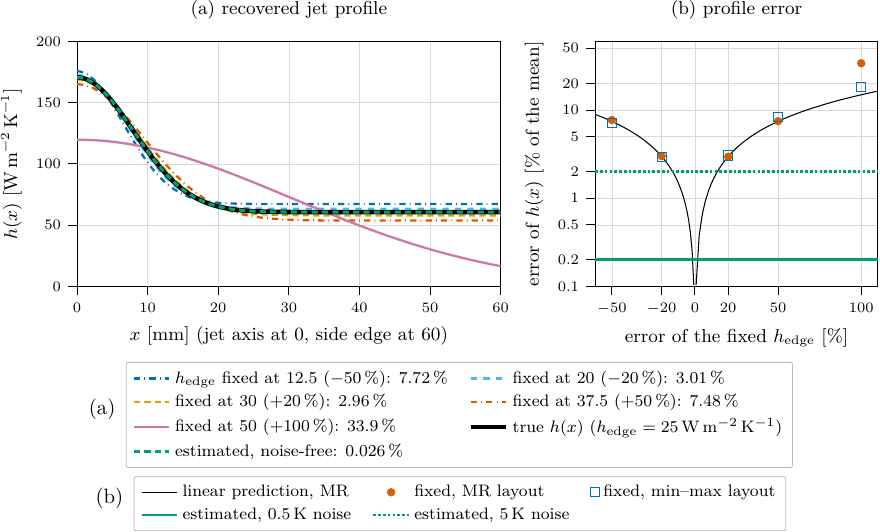}
\caption{Effect of an incorrectly fixed side-edge coefficient on the reconstructed jet-face profile (synthetic data at $\thb_{\mathrm{ref}}$, MR layout with ten sensors, noise-free fits on the inverse model). (a) Reconstructed $h(x)$ with $h_{\mathrm{edge}}$ fixed at $25(1+\delta)$\,\si{\watt\per\meter\squared\per\kelvin} and with $h_{\mathrm{edge}}$ estimated; the legend gives the RMS error of $h(x)$ (\% of the mean). (b) RMS error of $h(x)$ against $\delta$ for the MR and the min--max layout, with the linear prediction for the MR layout (\cref{eq:bias}) and the error of the joint estimate at \SI{0.5}{\kelvin} and \SI{5}{\kelvin} noise.}
\label{fig:bias_hx}
\end{figure}

The side-edge heat-transfer coefficient is usually prescribed rather than estimated. To quantify the consequences of an incorrect prescribed value, we fit synthetic data at the reference parameters while fixing $h_{\mathrm{edge}}$ at values ranging from 50\,\% below to 100\,\% above its true value (\cref{fig:bias_hx}).

The jet-face parameters compensate for the incorrect edge coefficient. When $h_{\mathrm{edge}}$ is fixed 20\,\% above its true value, the fitted $h_{\mathrm{base}}$ decreases by 4\,\% and the fitted jet width increases by 7\,\%, whereas $h_{\max}$ changes by only 1\,\%. The change in $h_{\mathrm{base}}$ is consistent with its temperature response being similar to that of $h_{\mathrm{edge}}$ (\cref{tab:allnodes_bounds}). These compensating changes nevertheless produce a 3\,\% error in the reconstructed profile $h(x)$, compared with 0.2\,\% when $h_{\mathrm{edge}}$ is estimated from measurements with \SI{0.5}{\kelvin} noise. Reducing the measurement noise does not remove the bias caused by prescribing an incorrect value of $h_{\mathrm{edge}}$ (\cref{eq:bias}).

The linear bias prediction agrees closely with the nonlinear fits for errors in $h_{\mathrm{edge}}$ of up to $\pm50\,\%$ (\cref{fig:bias_hx}b). For a $+100\,\%$ error, however, it underestimates the profile error. At this point, with the MR layout, the fitted $h_{\mathrm{base}}$ reaches its lower bound, and the fitted profile no longer resembles the true profile.

Prescribing $h_{\mathrm{edge}}$ is preferable only when its value is known more accurately than it could be estimated from the measurements: to within 0.5\,\% at \SI{0.5}{\kelvin} noise and 5\,\% at \SI{5}{\kelvin} noise (\cref{eq:breakeven}). Such accuracy is unlikely to be available in practice. In our CFD simulations with computed edge cooling, the mean value of $h_{\mathrm{edge}}$ increases from 26 to \SI{60}{\watt\per\meter\squared\per\kelvin} as $Re$ increases from 5000 to \num{15000} (\cref{tab:wrapped}). By contrast, estimating $h_{\mathrm{edge}}$ has a negligible effect on the accuracy of the reconstructed jet-face profile: at \SI{0.5}{\kelvin} noise, its predicted error is 0.20\,\%, compared with 0.19\,\% when $h_{\mathrm{edge}}$ is known exactly. Estimating $h_{\mathrm{edge}}$ is therefore preferable to prescribing an uncertain value. The corresponding comparison using CFD--CHT data is presented in \cref{subsec:res_cfd}.

\subsection{Validation with synthetic and CFD--CHT data}
\label{subsec:res_validation}

The results so far are based on linearized predictions. We assess their validity in two stages: first, through nonlinear fits to noisy synthetic data, and then using CFD--CHT data for which the true $h(x)$ is not Gaussian.

\subsubsection{Noisy synthetic data}
\label{subsec:res_mc}

At each noise level, we fit 200 noisy data sets for a strong point, a weak point, and the min--max layout at the three Reynolds numbers (\cref{subsec:validation}). At the strong point and with the min--max layout, the empirical standard deviations of the parameter estimates agree closely with the predicted bounds: the largest ratio of empirical standard deviation to predicted bound among the parameters lies between 0.93 and 1.14 across all noise levels (\cref{tab:c1_mc,tab:c2_mc}). All parameters are recovered within 5\,\% in every fit up to \SI{1}{\kelvin}. This fraction decreases at higher noise levels, as the predicted uncertainties approach and exceed the 5\,\% threshold.

\begin{figure}[tbp]
\centering
\includegraphics{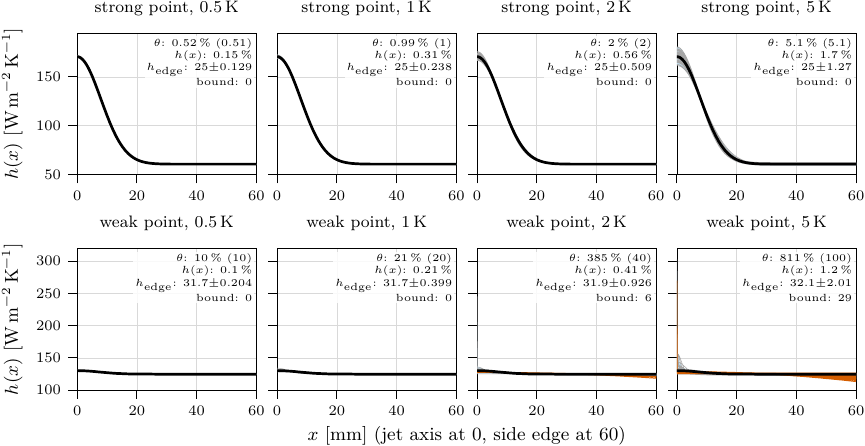}
\caption{Monte Carlo validation of the parameter and profile estimates in Case~2, shown through the reconstructed jet-face profile: 200 noisy inverse fits per panel (ten sensors), at the strong point ($\thb_{\mathrm{ref}}$, top) and the weak point (a near-flat jet, bottom), for 0.5--\SI{5}{\kelvin} noise. Black: true $h(x)$; gray: 60 of the fits; vermilion: fits that terminated at a parameter bound; blue band: 2.5--97.5\,\% of all fits. Panel annotations: $\theta$, largest empirical relative standard deviation of the four parameters, with the predicted bound (CRLB) in parentheses [\%]; $h(x)$, median RMS error of $h(x)$ (\% of the mean); $h_{\mathrm{edge}}$, recovered value [\si{\watt\per\meter\squared\per\kelvin}], mean $\pm$ standard deviation (true: 25 at the strong point, 31.8 at the weak point); bound, number of the 200 fits at a parameter bound.}
\label{fig:mc_hx}
\end{figure}

At the weak point, the linearized predictions remain accurate only at \SI{0.5}{\kelvin}. From \SI{1}{\kelvin} onward, the estimates exhibit greater scatter than predicted, and at the higher noise levels some fits terminate at parameter bounds. Nevertheless, in Case~2, the jet-face profile itself remains well recovered (\cref{fig:mc_hx}). The weak point corresponds to a nearly flat jet, for which the width has little influence on $h(x)$. Even at \SI{5}{\kelvin}, the median profile error is only 1.2\,\%. The edge coefficient is also recovered as $32.1\pm\SI{2.0}{\watt\per\meter\squared\per\kelvin}$, compared with the true value of 31.8. Since only one weak point was tested in each case, these results indicate a possible tendency rather than establishing a general behavior.

\begin{table}[htbp]
\centering
\caption{Monte Carlo validation of the Case~1 parameter estimates (200 fits per entry). Each entry gives the largest ratio, over the three parameters, of the empirical standard deviation to its Cram\'er--Rao bound / the percentage of fits in which all three parameters are recovered within 5\,\% of their true values.}
\label{tab:c1_mc}
\small\setlength{\tabcolsep}{4pt}
\begin{tabular}{@{}lcccc@{}}
\toprule
Case & \SI{0.5}{\kelvin} & \SI{1}{\kelvin} & \SI{2}{\kelvin} & \SI{5}{\kelvin} \\
\midrule
Strong ($\thb_{\mathrm{ref}}$) & 1.05 / 100 & 1.09 / 100 & 1.05 / 100 & 1.03 / 87 \\
Weak & 1.06 / 37.5 & 1.84 / 14.5 & 14.2 / 10 & 50.2 / 4.5 \\
Min--max, $Re=5000$ & 1.08 / 100 & 0.934 / 100 & 1.03 / 99.5 & 1.06 / 71 \\
Min--max, $Re=$\num{10000} & 1.01 / 100 & 1.03 / 100 & 1.04 / 100 & 1.06 / 80 \\
Min--max, $Re=$\num{15000} & 1 / 100 & 0.969 / 100 & 1.03 / 99.5 & 0.979 / 77.5 \\
\bottomrule
\end{tabular}
\end{table}

\begin{table}[htbp]
\centering
\caption{Monte Carlo validation of the Case~2 parameter estimates (200 fits per entry). Each entry gives the largest ratio, over the four parameters, of the empirical standard deviation to its Cram\'er--Rao bound / the percentage of fits in which all four parameters are recovered within 5\,\% of their true values.}
\label{tab:c2_mc}
\small\setlength{\tabcolsep}{4pt}
\begin{tabular}{@{}lcccc@{}}
\toprule
Case & \SI{0.5}{\kelvin} & \SI{1}{\kelvin} & \SI{2}{\kelvin} & \SI{5}{\kelvin} \\
\midrule
Strong ($\thb_{\mathrm{ref}}$) & 1.02 / 100 & 1.01 / 100 & 1 / 96.5 & 1.04 / 45.5 \\
Weak & 1.04 / 41.5 & 1.44 / 23.5 & 44 / 9.5 & 32.9 / 2 \\
Min--max, $Re=5000$ & 1.04 / 100 & 1.02 / 100 & 0.997 / 90.5 & 1.14 / 34 \\
Min--max, $Re=$\num{10000} & 1.03 / 100 & 1.08 / 100 & 1.05 / 88.5 & 1.07 / 33 \\
Min--max, $Re=$\num{15000} & 1 / 100 & 0.963 / 100 & 1.02 / 84 & 1 / 31.5 \\
\bottomrule
\end{tabular}
\end{table}

\subsubsection{CFD--CHT data}
\label{subsec:res_cfd}

We consider six CFD--CHT runs at $Re=5000$, \num{10000}, and \num{15000}, with the edge coefficient either prescribed at \SI{25}{\watt\per\meter\squared\per\kelvin} or computed by the CFD (the wrapped runs). Because the CFD-derived profiles are not Gaussian, even the best-fitting Gaussian profile has an error of 4.0--5.2\,\% in $h(x)$. This provides a benchmark for the profile-shape error inherent in the assumed parameterization. We test the main designs with unrestricted sensor positions. In each case, we report the one with the smallest mean error over the six runs, called the selected layout. The number of sensors therefore differs: in Case~1 it is the six-sensor min--max layout, the smallest one that achieves strong precision over 95\,\% of the map at \SI{0.5}{\kelvin}, whereas in Case~2 it is the ten-sensor MR layout for $\thb_{\mathrm{ref}}$.

\begin{figure}[tbp]
\centering
\includegraphics{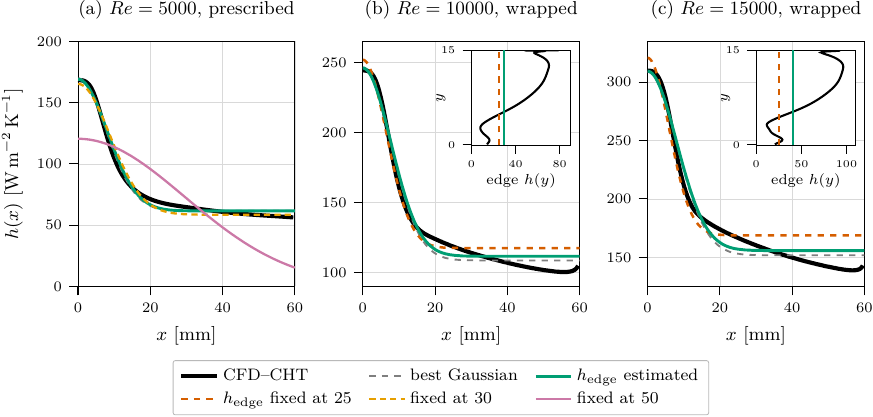}
\caption{Reconstructed jet-face profiles from CFD--CHT data, with $h_{\mathrm{edge}}$ estimated or fixed in the fit; fixed values in \si{\watt\per\meter\squared\per\kelvin}. (a) Edge coefficient prescribed at 25 in the CFD: $h_{\mathrm{edge}}$ estimated, or fixed 20 and 100\,\% too high (errors of $h(x)$: 6.3 and 31.3\,\%; MR layout, noise-free fits). (b), (c) Edge cooling computed by the CFD: $h_{\mathrm{edge}}$ estimated or fixed at 25, selected layout of each case, mean of 20 noisy fits (\SI{0.5}{\kelvin}); errors in \cref{tab:c1_cfd,tab:c2_cfd}. Insets: CFD coefficient along the edge ($y$ in \si{\milli\meter}), with the fixed (dashed) and estimated (solid) values.}
\label{fig:cfd_hx}
\end{figure}

With $h_{\mathrm{edge}}$ estimated, the selected layout remains within 0.5 percentage points of this benchmark on all six runs (\cref{tab:c2_cfd}), and all tested layouts remain within 1.3 percentage points. When $h_{\mathrm{edge}}$ is fixed at \SI{25}{\watt\per\meter\squared\per\kelvin}, the results of the selected layout are similar where this prescribed value is appropriate: on the prescribed runs and on the wrapped run at $Re=5000$ (\cref{tab:c1_cfd}). On the other two wrapped runs, however, the mean edge coefficients are 43 and \SI{60}{\watt\per\meter\squared\per\kelvin}, making the prescribed value substantially too low. The resulting errors in $h(x)$ increase to 7.3 and 9.5\,\% with the selected layout, compared with 5.0 and 5.5\,\% when $h_{\mathrm{edge}}$ is estimated. This advantage is not specific to the selected layout: with $h_{\mathrm{edge}}$ estimated, no tested layout produces errors above 5.6 and 6.0\,\% on these two runs. With $h_{\mathrm{edge}}$ fixed, the recovered jet profile is too narrow, with an excessively high peak and far-field level (\cref{fig:cfd_hx}b,c). This is the same bias identified in \cref{subsec:res_bias}, now observed with data that the assumed model cannot reproduce exactly.

In 11 of the 12 fits, the error of $h(x)$ is larger with all nodes than with the selected layout (\cref{tab:c1_cfd,tab:c2_cfd}). Note that more sensors are certain to reduce only the scatter caused by noise. All nodes would therefore give the smallest expected error if the data followed the assumed model. The CFD--CHT data do not, because their $h(x)$ is not Gaussian and, on the two higher-$Re$ wrapped runs in Case~1, the fixed $h_{\mathrm{edge}}$ is also too low. The error caused by this mismatch depends on the sensor positions, so more sensors do not necessarily reduce it.

The estimated $h_{\mathrm{edge}}$ should not, however, be interpreted as the true edge coefficient. On the wrapped runs, it is only about 0.7 times the CFD mean, although it increases with $Re$ in the same way (\cref{tab:c2_cfd}). The main reason is the strong spatial variation of the CFD-derived coefficient along the edge, which ranges from 8 to \SI{96}{\watt\per\meter\squared\per\kelvin} on the two higher-$Re$ runs (\cref{tab:wrapped}). The edge sensors lie near the bottom, where this coefficient is lowest. When the edge coefficient is instead set uniformly to its mean in a separate simulation, the estimate rises from about 0.7 to 0.9 times the mean. In addition, the CFD-derived jet-face profile continues to decrease near the edge, whereas the Gaussian parameterization approaches a constant far-field level. Consequently, the reconstructed $h(x)$ is about 10\,\% too high in this region (\cref{fig:cfd_hx}). The lower estimated $h_{\mathrm{edge}}$ may partly compensate for this profile mismatch. Thus, estimating $h_{\mathrm{edge}}$ improves the reconstruction of $h(x)$, but yields only an effective coefficient for the side edge.

The CFD--CHT simulations use the same adiabatic bottom face as the inverse model. These tests therefore do not show the error that heat loss from the bottom face would cause.

\begin{table}[htbp]
\centering
\caption{Case~1: reconstruction errors on CFD--CHT data. RMS error of the reconstructed $h(x)$ against the CFD $h(x)$ (\% of the mean) for the selected layout and for all candidate nodes, compared with the error of the best Gaussian fit to the CFD $h(x)$. The selected layout is the tested layout with the smallest mean error over the six runs, here the six-sensor min--max layout; errors are means over the noisy fits.}
\label{tab:c1_cfd}
\begin{tabular}{@{}lccc@{}}
\toprule
Run & best Gaussian fit & selected layout & all nodes \\
\midrule
$Re=5000$ & 4.31 & 4.78 & 7.19 \\
$Re=$\num{10000} & 4.69 & 5.22 & 7.65 \\
$Re=$\num{15000} & 5.01 & 5.51 & 7.55 \\
$Re=5000$, wrapped & 3.99 & 4.01 & 6.13 \\
$Re=$\num{10000}, wrapped & 4.62 & 7.28 & 6.72 \\
$Re=$\num{15000}, wrapped & 5.16 & 9.51 & 9.89 \\
\bottomrule
\end{tabular}
\end{table}

\begin{table}[htbp]
\centering
\caption{Case~2: reconstruction errors and estimated edge coefficients on CFD--CHT data. RMS error of $h(x)$ (\% of the mean) as in \cref{tab:c1_cfd}; the selected layout is here the ten-sensor MR layout for $\thb_{\mathrm{ref}}$. The last two columns compare the $h_{\mathrm{edge}}$ estimated with the selected layout with the CFD value (prescribed, or edge mean for the wrapped runs) [\si{\watt\per\meter\squared\per\kelvin}].}
\label{tab:c2_cfd}
\begin{tabular}{@{}lccccc@{}}
\toprule
Run & best Gaussian fit & selected layout & all nodes & $h_{\mathrm{edge}}$ (selected) & CFD \\
\midrule
$Re=5000$ & 4.31 & 4.43 & 5.38 & 22.6 & 25 \\
$Re=$\num{10000} & 4.69 & 4.79 & 5.87 & 20.8 & 25 \\
$Re=$\num{15000} & 5.01 & 5.09 & 6.11 & 19.1 & 25 \\
$Re=5000$, wrapped & 3.99 & 4.49 & 4.53 & 17.6 & 25.8 \\
$Re=$\num{10000}, wrapped & 4.62 & 5.04 & 5.33 & 29.4 & 43.4 \\
$Re=$\num{15000}, wrapped & 5.16 & 5.52 & 5.84 & 40.8 & 60.2 \\
\bottomrule
\end{tabular}
\end{table}

\section{Conclusions}
\label{sec:conclusions}
This study examined whether the heat-transfer coefficient $h(x)$ of a jet-cooled face can be estimated jointly with the side-edge coefficient $h_{\mathrm{edge}}$, which is usually prescribed, and how a small number of thermocouples should be positioned to enable this estimation. The main findings are:

\begin{enumerate}[leftmargin=*]
\item \emph{The edge coefficient should be estimated rather than prescribed.} Prescribing $h_{\mathrm{edge}}$ 20\,\% above its true value produces a 3\,\% error in $h(x)$, compared with 0.2\,\% when both coefficients are estimated at \SI{0.5}{\kelvin} noise. Prescribing $h_{\mathrm{edge}}$ is preferable only when its value is known to within 0.5\,\% at \SI{0.5}{\kelvin} noise or 5\,\% at \SI{5}{\kelvin} noise, which is unlikely in practice (\cref{subsec:res_bias}).

\item \emph{Ten well-placed sensors are sufficient over much of the parameter range at low noise.} At \SI{0.5}{\kelvin}, a single min--max layout achieves the 5\,\% relative standard-deviation criterion over 95.8\,\% of the $h_{\max}\times h_{\mathrm{base}}$ map. At \SI{1}{\kelvin}, comparable coverage (90.9\,\%) requires a layout optimized separately for each map point. The $h_{\mathrm{edge}}\times h_{\mathrm{base}}$ map is more demanding: at \SI{0.5}{\kelvin}, its min--max layout reaches 51.7\,\%. The limiting quantity is $h_{\mathrm{edge}}$: the jet-face profile $h(x)$ itself remains accurately determined up to \SI{2}{\kelvin} (\cref{subsec:res_layouts}).

\item \emph{Sensors near the bottom corner of the side edge matter most when $h_{\mathrm{edge}}$ is unknown.} At this location, the effects of $h_{\mathrm{edge}}$ and $h_{\mathrm{base}}$ are most readily distinguished. At \SI{0.5}{\kelvin}, ten equally spaced sensors below the jet face achieve the 5\,\% precision criterion nowhere on the $h_{\max}\times h_{\mathrm{base}}$ map. At the reference parameters, the MR design comes within 5\,\% of the lower bound on the largest relative standard deviation for any ten-sensor layout, leaving little room for further improvement (\cref{subsec:res_layouts}).

\item \emph{Restricted sensor positions reduce estimation precision.} At the reference parameters, restricting candidates to the installation grid increases the largest relative standard deviation by factors of 1.5 when $h_{\mathrm{edge}}$ is known (Case~1) and 1.4 when it is estimated (Case~2). Restricting them to surface-mounted locations increases it by factors of 3.6 and 3.9, respectively. The installation grid remains useful at \SI{0.5}{\kelvin}, whereas surface-mounted thermocouples achieve strong precision only over part of the parameter range (\cref{subsec:res_candsets}).

\item \emph{The approach remains useful when the jet profile is not Gaussian.} Nonlinear fits to noisy synthetic data confirm the predicted precision where the linearized analysis indicates good identifiability. On the CFD--CHT data, estimating $h_{\mathrm{edge}}$ keeps the profile-reconstruction error of the selected layout (smallest mean error of the tested layouts) within 0.5 percentage points of the best Gaussian-fit error. With $h_{\mathrm{edge}}$ prescribed at \SI{25}{\watt\per\meter\squared\per\kelvin}, the corresponding error rises to as much as 9.5\,\%, compared with 5.5\,\% when it is estimated. However, the estimated $h_{\mathrm{edge}}$ is approximately 30\,\% lower than the mean of the CFD-derived values on the wrapped runs and should therefore be interpreted as an effective coefficient (\cref{subsec:res_validation}).
\end{enumerate}

Sensors should therefore be distributed across regions with distinct parameter sensitivities, including the side edge, rather than placed at uniform intervals. The specific locations identified here apply to the plate geometry, jet parameter range, and observation time considered, but the design procedure can be repeated for other configurations. The main limitations are the assumption of a stationary Gaussian jet-face profile and a constant side-edge coefficient, the adiabatic bottom-face boundary condition, the neglect of radiation, and the assumption of independent sensor errors with equal variance. Future work will extend the design to other profile shapes and to moving or pulsating jets, and will validate the proposed layouts experimentally.

\section*{Declaration of generative AI and AI-assisted technologies in the manuscript preparation process}
During the preparation of this work, the authors used Claude (Anthropic), through Claude Code, for manuscript editing and proofreading, development and refinement of computational and post-processing code, and assistance with figure preparation and document automation. All scientific content, numerical results and conclusions are the authors' own. The authors reviewed and edited all AI-assisted outputs and take full responsibility for the content of the published article.

\section*{Declaration of competing interest}
The authors declare that they have no known competing financial interests or personal relationships that could have appeared to influence the work reported in this paper.

\section*{Data availability}
Data will be made available on request.

\section*{Acknowledgements}
Arijit Hazra acknowledges the financial support provided by the Ramanujan Fellowship (RJF/2022/000046), administered by the Anusandhan National Research Foundation (ANRF), India. The authors also thank the Indian Institute of Technology Palakkad for providing access to the Madhava cluster.

\appendix

\section{Finite-element sensitivities}
\label{app:fem_sens}

This appendix describes the discretization and forward sensitivity equations used to construct the candidate sensor Jacobians. Applying linear Lagrange elements in space and backward Euler in time to the weak form of \crefrange{eq:pde}{eq:bot} gives
\begin{align}
\mathbf{A}(\thb)\,\mathbf{T}^{n+1}
=\frac{1}{\Delta\ttil}\mathbf{M}\,\mathbf{T}^n,\qquad
\mathbf{A}=\frac{\mathbf{M}}{\Delta\ttil}
+\mathbf{K}+\mathbf{B}_{\mathrm{top}}(\thb)
+\Biedge\,\mathbf{B}_{\mathrm{edge}},
\label{eq:fem}
\end{align}
where $\mathbf{M}$ and $\mathbf{K}$ are the mass and stiffness matrices, respectively, and the Robin boundary matrices are
\begin{align*}
(\mathbf{B}_{\mathrm{top}})_{ij}
&=\int_{\Gamma_{\mathrm{top}}}\Bi\,\phi_i\phi_j\,\dd s,
\\
(\mathbf{B}_{\mathrm{edge}})_{ij}
&=\int_{\Gamma_{\mathrm{edge}}}\phi_i\phi_j\,\dd s.
\end{align*}
The adiabatic bottom contributes no boundary matrix. Differentiating \cref{eq:fem} with respect to $\theta_p$ and defining $\mathbf{s}_p^n=\partial\mathbf{T}^n/\partial\theta_p$ gives the forward sensitivity system
\begin{align}
\mathbf{A}\,\mathbf{s}_p^{n+1}
=\frac{1}{\Delta\ttil}\mathbf{M}\,\mathbf{s}_p^n
-\pd{\mathbf{A}}{\theta_p}\mathbf{T}^{n+1},
\qquad
\mathbf{s}_p^0=\mathbf{0}.
\end{align}
The initial sensitivity is zero because the initial temperature is independent of $\thb$. The mass and stiffness matrices do not depend on $\thb$, so only the Robin matrices contribute to $\partial\mathbf{A}/\partial\theta_p$. For a jet-face parameter, $\partial\mathbf{A}/\partial\theta_p$ is the top boundary matrix assembled with weight $\partial\Bi/\partial\theta_p$; for $\theta_p=\Biedge$, it is $\mathbf{B}_{\mathrm{edge}}$. The row of the measurement Jacobian associated with candidate $i$ and observation time $t_k$ is $\mathbf{H}_i\mathbf{s}_p^k$, where $\mathbf{H}_i$ extracts the value at candidate $i$ (\cref{subsec:representations}).

Since the coefficients are time independent for a fixed $\thb$, $\mathbf{A}$ is constant over time, and its factorization can be reused for the forward solve and all $P$ sensitivity sequences. The method therefore requires one sensitivity sequence per unknown parameter and provides sensitivities at every mesh node.

For the Gaussian profile in \cref{eq:gaussian}, define $r=\xt/\sigma$ and $f=\exp(-r^2)$. The derivatives entering the top-boundary contribution to the sensitivity equations are
\begin{align}
\pd{\Bi}{\sigma}
&=(\Bimax-\Bibase)\frac{2r^2}{\sigma}f,
&
\pd{\Bi}{\Bimax}&=f,
&
\pd{\Bi}{\Bibase}&=1-f.
\end{align}
The sensitivity equation keeps the same form for other profile families; only $\Bi$ and its derivatives with respect to the parameters change.

\begin{figure}[tbp]
\centering
\includegraphics{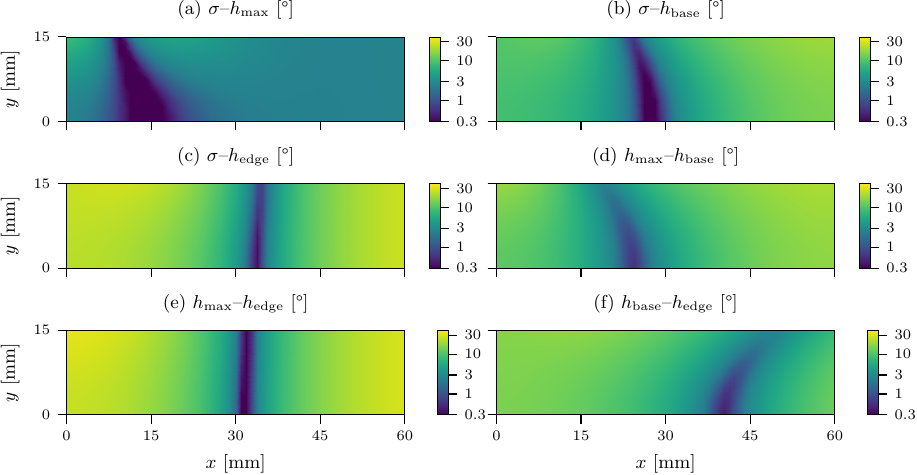}
\caption{Angle between parameter-sensitivity histories, $\arccos|c_{pq}|$ (\cref{eq:sens_cos}), at $\thb_{\mathrm{ref}}$, for all six pairs of the Case~2 parameters. The plate and orientation are the same as in \cref{fig:sens_fields}; all panels use a common logarithmic color scale. Panels (a), (b), and (d) also apply to Case~1, because the sensitivity histories do not depend on whether $h_{\mathrm{edge}}$ is treated as known or estimated. A small angle indicates that a sensor at that location alone cannot readily distinguish the two parameters. The map does not show how well several sensors together separate the parameters.}
\label{fig:sens_angles}
\end{figure}

\Cref{fig:sens_angles} maps the angle $\arccos|c_{pq}|$ between the sensitivity histories of each parameter pair (\cref{eq:sens_cos}) at $\thb_{\mathrm{ref}}$. For each pair, the angle reaches a minimum between \SI{0.4}{\degree} and \SI{1.3}{\degree} within a narrow spatial band. Such small angles indicate that the two parameters produce nearly proportional temperature responses at those locations, making them difficult to distinguish using measurements there alone. The bands occur at different positions: \SIrange{9}{14}{\milli\meter} for $\sigma$--$h_{\max}$, \SIrange{20}{35}{\milli\meter} for the four pairs combining $\sigma$ or $h_{\max}$ with $h_{\mathrm{base}}$ or $h_{\mathrm{edge}}$, and \SIrange{40}{48}{\milli\meter} for $h_{\mathrm{base}}$--$h_{\mathrm{edge}}$. Away from its low-angle band, the $\sigma$--$h_{\max}$ angle is at most \SI{7.4}{\degree} at the candidate locations, with its largest value on the jet axis just below the jet face. In contrast, the angles between $h_{\mathrm{edge}}$ and either $\sigma$ or $h_{\max}$ reach \SIrange{28}{33}{\degree} beneath the jet. Combining measurements from locations on different sides of a low-angle band can improve the separation of the corresponding parameters.

\section{Verification and supplementary results}
\label{app:verification}

This appendix verifies the sensitivities, the discretization and the optimality of the relaxed design, and gives supplementary results for the parameter range, for the restricted sensor positions and for the mesh of the CFD--CHT simulations.

The finite-element sensitivities were verified against central finite differences at $\thb_{\mathrm{ref}}$, using relative perturbations of $10^{-5}$ and $10^{-6}$. For every parameter in both cases, the relative $L^2$ difference between the finite-element and finite-difference sensitivity columns is below $10^{-7}$ for the better of the two step sizes.

The effect of discretization was assessed using the Monte Carlo tests of \cref{subsec:res_mc}. Their synthetic data were generated using a forward model refined by a factor of eight in each spatial direction and in time. At \SI{0.5}{\kelvin}, the maximum bias across all tested parameter points and parameters is 1.1 times the corresponding Cram\'er--Rao standard deviation when the inverse model uses the design mesh. Refining the inverse model by a factor of two in both space and time reduces this ratio to at most 0.5. The inverse estimates reported in this paper therefore use the refined model. The predicted precision is much less sensitive to discretization: refining both the mesh and the time step by a factor of two or four changes the predicted standard deviations of the MR layouts at $\thb_{\mathrm{ref}}$ by less than 0.1\,\% of their values.

\subsection{Checks of the certified designs}
\label{app:design_checks}

At $\thb_{\mathrm{ref}}$, the relaxed D-optimal design satisfies the Karush--Kuhn--Tucker (KKT) optimality conditions for the capped relaxation, which generalize the Kiefer--Wolfowitz equivalence conditions to the case in which each candidate location can receive at most one unit of design weight. With $d_i(\mathbf{w})=\operatorname{tr}[\F(\mathbf{w})^{-1}\F_i]$ and a common threshold $\tau$, these conditions are $d_i=\tau$ where $0<w_i<1$, $d_i\leq\tau$ where $w_i=0$, and $d_i\geq\tau$ where $w_i=1$ \citep{kiefer_equivalence_1960}. In Case~2, the maximum KKT-condition violation and the Frank--Wolfe gap (\cref{eq:fw_gap}) are both below $10^{-6}$.

The unit eigenvector of the smallest eigenvalue of the relative Fisher matrix for the Case~2 MR design, expressed in relative parameter changes, is $(+0.73,-0.32,-0.17,+0.58)$ in the parameter order $(\sigma,h_{\max},h_{\mathrm{base}},h_{\mathrm{edge}})$. It represents a trade-off in which the additional cooling from a wider jet and a larger edge coefficient is compensated by lower peak and far-field coefficients. Across the D, A, E, K, and MR designs, the CRLB-implied correlations range from $-0.91$ to $-0.89$ for $\sigma$--$h_{\max}$ and from $-0.90$ to $-0.86$ for $h_{\mathrm{base}}$--$h_{\mathrm{edge}}$. The magnitude of the correlation between $h_{\max}$ and $h_{\mathrm{edge}}$ remains below 0.2. In Case~1, the corresponding correlation between $\sigma$ and $h_{\max}$ ranges from $-0.94$ to $-0.90$.

\subsection{Further results on the errors of the edge coefficient and the jet profile}
\label{app:edge_factors}

The Case~2 parameter points are divided into five equal groups by $h_{\mathrm{edge}}$. In each group, the median edge-coefficient uncertainty $e_{\mathrm{edge}}$ of the widest third of the jets is larger than that of the narrowest third. The ratio ranges from 1.1 to 1.4 with a layout optimized for each parameter point, from 1.3 to 1.6 with the min--max layout, and from 1.4 to 2.1 with all candidate nodes.

The level and shape of the reconstructed jet-face profile (\cref{eq:level_shape}) are determined more precisely than $h_{\mathrm{edge}}$. With a layout optimized for each parameter point at \SI{0.5}{\kelvin}, $e_{\mathrm{level}}$ is at most 0.216\,\% and $e_{\mathrm{shape}}$ at most 1.38\,\% over the parameter domain. Since these uncertainty measures scale linearly with the noise standard deviation, the level remains below 5\,\% up to \SI{5}{\kelvin} throughout the domain, while the shape remains below 5\,\% up to \SI{2}{\kelvin} at all but 5 points.

\subsection{Further results on one layout for the whole range}
\label{app:one_layout}

The first-order Sobol' index (\cref{eq:sobol_index}) of $\sigma$ for the mean position of the shoulder sensors is $\mathcal{S}_\sigma=0.996$. Here, shoulder sensors are defined as those located between 4 and \SI{50}{\milli\meter} from the jet axis. The corresponding indices for $h_{\max}$ and $h_{\mathrm{base}}$ are each below 0.01. The mean position changes by less than \SI{1}{\milli\meter} as either $h_{\max}$ or $h_{\mathrm{base}}$ varies. The indices are computed from the Case~1 layouts optimized for each point of the complete grid of 2646 points with $h_{\max}\geq\SI{195}{\watt\per\meter\squared\per\kelvin}$, on which every combination of the parameters lies in the box. The group contains three to five sensors at every point.

The fraction of parameter samples excluded from the design because no ten-sensor layout can achieve strong precision at \SI{0.5}{\kelvin} is 2.0--2.5\,\% for the finite-element candidate set, 2.8--3.5\,\% for the installation grid, and 7--12\,\% for the surface candidate set.

On 100 pairs $(h_{\max},h_{\mathrm{base}})$ not used in the Case~2 design, taking the worst case over the hidden parameters, the min--max layout achieves strong precision for 98\,\% of the pairs at \SI{0.5}{\kelvin} and 64\,\% at \SI{1}{\kelvin}. The best of the layouts designed for single parameter points, used for all pairs, achieves 93\,\% and 81\,\%, respectively. Thus, the min--max layout performs better at low noise, but not at the higher noise level.

\subsection{Tests of the grid and surface layouts}
\label{app:grid_surface}

The Monte Carlo tests of \cref{subsec:res_mc} were repeated at \SI{0.5}{\kelvin} with sensors restricted to the installation grid and to the surfaces. For both candidate sets, the nonlinear fits agree with the predicted precision at the strong and weak points. Agreement is poorer at an additional poor point, where the largest predicted relative standard deviation is at least 25\,\% and the linearized approximation is less reliable. At the tested Case~2 parameter point not used in the design, all four parameters are recovered to within 5\,\% in 85.5\,\% of the fits using the grid-based min--max layout, compared with 75.5\,\% using the surface-based layout. With the best of the layouts designed for single parameter points, the corresponding success rates are 95\,\% and 73.5\,\%.

For the CFD--CHT data, the reconstructed $h(x)$ errors obtained with grid sensors are close to those obtained with unrestricted layouts, whereas surface-based layouts give larger errors (\cref{tab:candsets}). When $h_{\mathrm{edge}}$ is fixed at \SI{25}{\watt\per\meter\squared\per\kelvin}, the ten-sensor surface layouts perform poorly for the runs with computed edge cooling at $Re=\num{10000}$ and $\num{15000}$. In noise-free fits, the profile errors reach 57--82\,\%, and every fit stops at the upper limit of $h_{\max}$. When $h_{\mathrm{edge}}$ is estimated, the MR layout for $\thb_{\mathrm{ref}}$ on the surface candidates keeps the error near 6\,\% for all three runs with computed edge cooling. The two layouts for the whole range perform substantially worse: the errors are 18--29\,\% for the min--max layout and 21--43\,\% for the mean-log-det layout.

\subsection{Mesh study of the simulations with computed edge cooling}
\label{app:cfd_mesh}
\begin{figure}[htbp]
\centering
\includegraphics{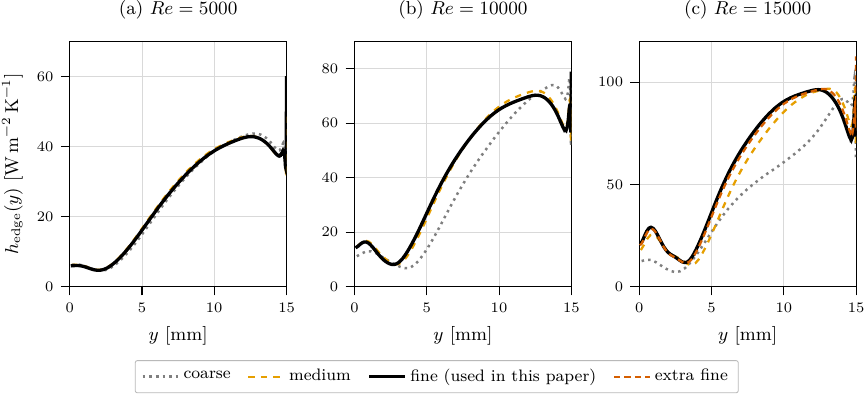}
\caption{Mesh study of the wrapped-side CFD--CHT simulations: time-averaged edge coefficient $h_{\mathrm{edge}}(y)$ along the side edge, from the bottom ($y=0$) to the jet face ($y=\SI{15}{\milli\meter}$), at the three Reynolds numbers. The fine mesh has about \num{200000} cells and the extra-fine mesh, computed at $Re=\num{15000}$, about \num{480000}. The values in the last cells below the upper corner depend on the mesh. All changes given in the text are relative to the finer mesh, with $h(x)$ compared for $x\le\SI{59.5}{\milli\meter}$ and the mean $h_{\mathrm{edge}}$ taken as in \cref{tab:wrapped}.}
\label{fig:edge_mesh}
\end{figure}

The three wrapped-side simulations were repeated on two coarser meshes and, at $Re=\num{15000}$, also on a finer one (\num{110000} instead of \num{60000} steady iterations), with a refinement factor of 1.5 in each direction from one level to the next. The fine mesh is the one used in this paper (\cref{fig:edge_mesh}). From the medium to the fine mesh, $h(x)$ changes by at most 0.8\,\%, and the mean edge coefficient by 1.4\,\%, 0.7\,\% and 5.9\,\% at $Re=5000$, \num{10000} and \num{15000}, respectively. From the fine to the extra-fine mesh at $Re=\num{15000}$, the changes are 0.3\,\% and 1.2\,\%. The sensor layouts do not depend on these simulations.

The recovery tests remain consistent, because the temperatures and the reference $h(x)$ come from the same simulation.

\end{document}